\documentclass[aps,prl,reprint,superscriptaddress]{revtex4-2}
\usepackage{amsmath,amsfonts,graphicx} 
\usepackage{amssymb,mathtools}
\usepackage{soul}
\usepackage[T1]{fontenc}
\usepackage{xcolor}
\usepackage{hyperref}
\hypersetup{hidelinks}          
\usepackage{orcidlink}
\newcommand{\orcid}[1]{\orcidlink{#1}\,}

\newcommand{\E}{\mathbb{E}}
\newcommand{\Prob}{\mathbb{P}}
\renewcommand{\d}{\mathrm{d}}

\DeclareMathOperator{\Var}{Var}

\begin{document}

\title{Conformity and Independence in Collective Search}

\author{\orcid{0009-0003-7097-1347}Josh Satter}
\affiliation{Department of Mathematical Sciences, University of Cincinnati, Cincinnati, OH 45221}
\author{\orcid{0009-0009-1155-3042}Alexander Krol}
\affiliation{Department of Electrical and Computer Engineering, Duke University, Durham, NC 27708}
\author{\orcid{0000-0003-2208-026X}Sean D Lawley}
\affiliation{Department of Mathematics, University of Utah, Salt Lake City, UT 84112}
\author{\orcid{0000-0002-3534-2102}Hyunjoong Kim}
\email{hyunjoong.kim@uc.edu}
\affiliation{Department of Mathematical Sciences, University of Cincinnati, Cincinnati, OH 45221}

\date{\today}

\begin{abstract}
Many biological processes are triggered by the first of many searchers to find a target. Such redundancy is thought to make search fast and precise, but these benefits assume independent searchers. 
A common environment introduces correlations between the searchers, and such conformity may degrade these benefits. 
In this Letter, we identify the critical scale of independence at which conformity and group size balance in a canonical model of stochastic search. 
At this critical scale, we obtain every moment of the fastest first-passage time of many correlated searchers in closed form. 
Our results refine the redundancy principle: many searchers make search fast and precise only if they are sufficiently independent.
\end{abstract}

\maketitle

\noindent\textit{Introduction}---Many events in biology and behavior are triggered by the first of many molecules, cells, or individuals to act. Calcium release in a dendritic spine is set off by the first of thousands of ions to bind a receptor~\cite{basnayake2019}, fertilization is achieved by the first of millions of sperm cells to find the egg~\cite{meerson2015}, and a group's response depends on the first of its members to decide~\cite{Stickler2023, linn2024}. The theory of extreme first-passage times reveals that such ``redundancy'' \cite{meerson2015} makes  stochastic search both fast and precise, which is termed the redundancy principle~\cite{schuss2019}. Indeed, for independent diffusive searchers, the time for the fastest searcher to find a target and its relative fluctuations vanish as searchers are added~\cite{weiss1983, lawley2020universal}. 
Such precision matters whenever a cell must trigger an event at a reliable
time, from the lysis of a bacterium by a phage~\cite{ghusinga2017} to the
release of neurotransmitter at a synapse~\cite{sabatini1999timing}.

\begin{figure}[b]
    \centering
    \includegraphics[width=\columnwidth]{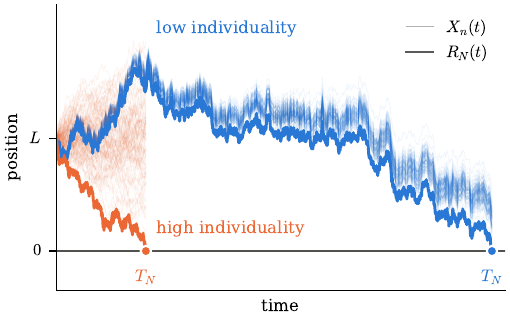}
    \caption{A schematic of redundant search with shared noise, for low individuality (blue) and high individuality (orange). Among $N$ searchers with trajectories $X_n(t)$, the leading searcher $R_N(t)$ reaches the target first, at the fastest first-passage time $T_N$. 
    }
    \label{fig:paths}
\end{figure}

\begin{figure*}[t]
    \centering
    \includegraphics[width=\textwidth]{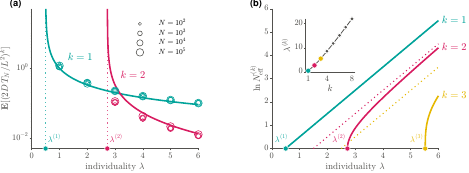}
    \caption{Moments of the fastest first-passage time and the effective number of independent searchers. (a) Rescaled moments $\E[(2DT_N/L^2)^k]$ for $k=1,2$ against $\lambda$. Solid curves show the limit in Eq.~\eqref{eq:main}, and dotted vertical lines mark the thresholds $\lambda^{(k)}$. Markers show Monte Carlo estimates for $N=10^2$ to $10^5$. (b) Effective number of independent searchers, $\ln N_{\rm eff}^{(k)}$, for $k=1,2,3$. Each solid curve starts at its threshold $\lambda^{(k)}$ (dot), and dotted lines show the large-$\lambda$ asymptotes $\lambda-(2k-1)/2$. Inset: thresholds $\lambda^{(k)}$ against $k$.}
    \label{fig:moments}
\end{figure*}

These conclusions assume independence. However, a common environment introduces correlations and so searchers share part of their noise. 
For example, a moving target changes its distance to every searcher at once \cite{redner1999lamb}.
The split between shared (extrinsic) and individual (intrinsic) noise is familiar from gene expression~\cite{elowitz2002,swain2002}. 
Unlike individual noise, shared noise cannot be averaged away by adding searchers, so it indelibly affects the fastest arrival, and such correlations can reshape extreme value statistics~\cite{majumdar2020, Hass2024, Stickler2023, tung2025passage}. 
Groups of people face the same problem when shared training and information lead
them to conform.
In the limiting case of perfect correlation, all searchers move synchronously and therefore collapse to a single searcher, whose mean time to hit a target in one dimension is infinite. 
Only the independent part of the noise, which we call \emph{individuality}, breaks this conformity. 
How much individuality is required to make redundant search fast and precise? 

In this Letter, we answer this question for $N\gg1$ diffusive searchers in one dimension 
with correlation $\rho\in[0,1]$ between any two searchers.
Strong correlation ($\rho\approx1$) promotes conformity, while a large group
($N\gg1$) lets even weak individuality produce an exceptional outlier. 
These two effects balance when $1 - \rho = \lambda/\ln N\ll1$, so that $\lambda=\mathcal{O}(1)$ measures individuality. 
This critical scale separates the success and failure of redundancy.  If the independent fraction $1-\rho$ decays slower than $1/\ln N$, then the fastest search time vanishes in mean as searchers are added, whereas this mean time diverges if  $1-\rho$ decays faster than $1/\ln N$. 
At the critical scale, we obtain every moment of the fastest search time in closed form as $N\to\infty$. 
Speed and precision each fail below separate thresholds of $\lambda$. 
In between these thresholds, search is fast on average but its variance is infinite, because individuality gives the fastest searcher a deterministic drift that is too weak to suppress the shared noise.


\noindent\textit{Model}---Consider $N$ searchers on the positive half-line with an absorbing target at the origin. Searcher $n$ follows 
\begin{align}
    \d X_n(t) = \d Z(t) + \d V_n(t), \quad X_n(0) = L>0,
    \label{eq:model}
\end{align}
where $Z, V_1,\dots,V_N$ are independent mean-zero Brownian motions with $\Var(\d Z) = 2\rho D\,\d t$ and $\Var(\d V_n) = 2(1-\rho)D\,\d t$. Each searcher thus has diffusivity $D$, and any two searchers have correlation $\rho\in[0,1]$. We call $Z$ the shared noise and $V_n$ the individuality of searcher $n$. Searcher $n$ finds the target at time $\tau_n = \inf\{t\ge0 : X_n(t)\le0\}$, and the search ends at the fastest time,
\begin{align}
    T_N = \min_{1\le n\le N}\tau_n.
    \label{eq:TN}
\end{align}
Equivalently, $T_N$ is the capture time in the lamb--lion problem~\cite{krapivsky1996, redner1999lamb}, where $X_n$ is the distance between a prey of diffusivity $\rho D$ and the $n$th of $N$ predators, each of diffusivity $(1-\rho)D$. In this framing, our question becomes how the capture time depends on the number of predators and how their diffusivity compares to prey diffusivity. 

Figure~\ref{fig:paths} shows sample paths for low and high individuality $\lambda$. 
The behavior of $T_N$ is known at the limits $\rho=0$ and $\rho=1$. 
When the searchers are completely independent ($\rho=0$), every moment vanishes as~\cite{lawley2020universal}
\begin{align}
    \E\big[T_N^k\big] \sim \Big(\frac{L^2}{4D\ln N}\Big)^{k}, \qquad k\ge1,
    \label{eq:indep}
\end{align}
where ``$f\sim g$'' denotes $\lim f/g=1$. 
When the searchers have no individuality ($\rho=1$), they move synchronously, and $T_N$ reduces to a single first-passage time, and thus $\E[T_N^k]=\infty$ for all $k\ge1$~\cite{redner2001}.

Between these two limits, conformity, individuality, and group size compete to control $T_N$. The position of the leading searcher is
\begin{align}
    \begin{split}
        R_N(t) &:= \min_{1\le n\le N}X_n(t)
        = L + Z(t) + \min_{1\le n\le N}V_n(t),
    \end{split}
    \label{eq:RN}
\end{align}
and thus $T_N = \inf \{ t \geq 0 : R_N(t) \leq 0\}$. The shared noise $Z(t)$ term is common to all searchers, 
and its characteristic scale $\sqrt{2\rho Dt}$ does not depend on $N$. The individuality term $\min_nV_n(t)$ scales as $-2\sqrt{(1-\rho)Dt\ln N}$ for large $N$~\cite{Resnick1987extreme}. These two terms are comparable even when $1-\rho$ is as small as $\mathcal{O}(1/\ln N)$. We thus allow the correlation to depend on group size, $\rho=\rho_N$, and measure individuality by
\begin{align}
    \lambda := \lim_{N \to \infty}(1-\rho_N)\ln N.
    \label{eq:lambdaN}
\end{align}

\noindent\textit{All moments}---The fastest first-passage time $T_N$ changes character at the scale in \eqref{eq:lambdaN}. We prove that~\cite{SM}
\begin{align}
    \lim_{N\to\infty}\E[T_N] =
    \begin{cases}
        \infty, & \lambda \le 1/2,\\
        \dfrac{L^2}{2D(2\lambda-1)}, & \lambda \in(1/2,\infty),\\
        0, & \lambda = \infty.
    \end{cases}
    \label{eq:mean-cases}
\end{align}
If $\lambda = 0$, then $T_N$ converges in distribution to the first-passage time of a single searcher, and redundancy fails completely. If $\lambda =\infty$, then every moment of $T_N$ vanishes as for independent searchers. 
If $\lambda\in(0,\infty)$, the mean is finite only above a first threshold, $\lambda^{(1)}=1/2$. 

The mean~\eqref{eq:mean-cases} generalizes to every integer moment~\cite{SM},
\begin{align}
    \lim_{N\to\infty}\E\big[T_N^k\big] =
    \begin{cases}
        \bigg(\dfrac{L^2}{2D}\bigg)^{k}\dfrac{1}{\mathcal{H}_{2k}(\sqrt{2\lambda})}, & \lambda>\lambda^{(k)},\\[2mm]
        \infty, & \lambda\le\lambda^{(k)},
    \end{cases}
    \label{eq:main}
\end{align}
where $\mathcal{H}_n$ are the (probabilists') Hermite polynomials, generated by $\exp(ux-u^2/2)=\sum_{n\ge0}u^n\mathcal{H}_n(x)/n!$, and $\lambda^{(k)}:=h_{2k}^2/2$ with $h_n$ the largest root of $\mathcal{H}_n$. 
Simulations approach Eq.~\eqref{eq:main} slowly in $N$ (Fig.~\ref{fig:moments}a). For $\lambda$ near $\lambda^{(2)}$, the second moment is dominated by rare, long searches that $10^4$ samples do not resolve~\cite{SM}.

At fixed individuality $\lambda\in(0,\infty)$, correlated searchers are slower than independent searchers because the moments in Eq.~\eqref{eq:main} do not vanish as $N\to\infty$, in contrast to Eq.~\eqref{eq:indep}. 
Instead, infinitely many correlated searchers act like a finite number of independent searchers. Setting Eq.~\eqref{eq:main} equal to Eq.~\eqref{eq:indep} defines an effective number $N_{\rm eff}^{(k)}$ of independent searchers whose $k$th moment equals that of infinitely many correlated searchers. 
For the mean, $N_{\rm eff}^{(1)}=e^{\lambda-1/2}$, but
no single effective searcher number makes every moment agree, as higher moments give a smaller effective number (Fig.~\ref{fig:moments}b). Thus, shared noise not only reduces the effective number of searchers but also reshapes the search time \textit{distribution} \cite{lawley}.



The moments of the search time become finite one at a time as individuality increases. The $k$th moment in Eq.~\eqref{eq:main} is finite if and only if $\lambda>\lambda^{(k)}$. 
The thresholds increase, $0<\lambda^{(1)}<\lambda^{(2)}<\cdots$, as shown in the inset of Fig.~\ref{fig:moments}b, so higher moments require more individuality to be finite. 
For low individuality ($\lambda\le\lambda^{(1)}=1/2$) the mean diverges (as for a single searcher), and thus redundancy fails to accelerate search. 
For intermediate individuality ($\lambda^{(1)}<\lambda\le\lambda^{(2)}=(3+\sqrt6)/2\approx2.72$), the mean is finite as $N\to\infty$, but the variance diverges. 
Only if individuality is sufficiently high ($\lambda>\lambda^{(2)}$) are the mean and variance finite, and the coefficient of variation can then be made arbitrarily small by taking $\lambda$ large,
\begin{align*}
    \lim_{N\to\infty}\frac{\sqrt{\Var(T_N)}}{\E[T_N]}
    =\sqrt{\frac{8\lambda-2}{4\lambda^2-12\lambda+3}}
    \approx\sqrt{\frac{2}{\lambda}}\quad\text{if }\lambda\gg1,
\end{align*}
in which case search is both fast and precise.

\begin{figure}[b]
    \centering
    \includegraphics[width=\columnwidth]{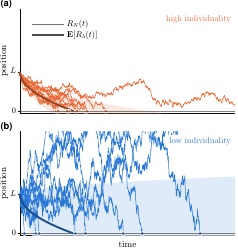}
    \caption{{Individuality} sets the speed, shared noise sets the tail. As $N\to\infty$, the leading searcher $R_N(t)$ (thin curves) converges to $R_\lambda(t)$, whose mean $\E[R_\lambda(t)]$ (thick curve) drifts toward the target because of individuality, and whose fluctuations (shaded band, one standard deviation of $R_\lambda(t)$) come from the shared noise. Each realization ends at its first-passage time $T_N$ (dots). (a) When individuality is high, the drift dominates and the band moves toward the target, so $T_N$ concentrates around the time the mean reaches the target, and its tail is steeper. (b) When individuality is low, the shared noise dominates and the band spreads away from the target, so $T_N$ is broadly distributed, and its tail is heavy.}
    \label{fig:mechanism}
\end{figure}

\noindent\textit{Speed from individuality, tails from shared noise}---The thresholds $\lambda^{(k)}$ follow from the motion of the leading searcher. We prove~\cite{SM} that the path of the leading searcher, $R_N(t)$ in \eqref{eq:RN}, converges in probability as $N\to\infty$ to a diffusion process with diffusivity $D$ and drift velocity $-\sqrt{\lambda D/t}$, 
\begin{align}
    R_\lambda(t) = L + \sqrt{2D}\,W_0(t) - 2\sqrt{\lambda Dt},
    \label{eq:Rlambda}
\end{align}
where $W_0:= Z/\sqrt{2\rho D}$ is the shared noise normalized to a standard Brownian motion, and thus as $N\to\infty$,
\begin{align}
    T_N \to \tau_\lambda := \inf\{t\ge0 : R_\lambda(t)\le0\}\quad\text{in probability}.
    \label{eq:taulambda}
\end{align}
The individuality term in Eq.~\eqref{eq:RN} yields the deterministic displacement $-2\sqrt{\lambda Dt}$ in \eqref{eq:Rlambda} because the smallest of many Gaussians concentrates near its typical value. This drift accelerates search because it brings the leading searcher to the target in typical realizations. The shared term $Z(t)$ in \eqref{eq:RN} becomes the sole source of noise in \eqref{eq:Rlambda}. As $\rho_N\to1$, this term carries the entire diffusivity $D$, exactly as for a single searcher. Since the drift displacement and the noise both grow in time as $\sqrt t$, the drift never overwhelms the noise. Therefore, rare paths in which the noise carries every searcher far from the target persist, and these long searches control the large-time tail of the probability distribution of $T_N$ (Fig.~\ref{fig:mechanism}). These slow searches affect the variance more strongly than the mean, which is why the variance is infinite and the mean finite for intermediate individuality (i.e.\ if $\lambda\in(\lambda^{(1)},\lambda^{(2)}]$). 

The limit process $R_\lambda$ also locates the thresholds $\lambda^{(k)}$ and suggests the moment formula in \eqref{eq:main}. Since the drift displacement in \eqref{eq:Rlambda} scales as $\sqrt t$, Brownian first passage to a $\sqrt t$ boundary~\cite{breiman1967,novikov1971,SM} gives
\begin{align*}
    \mathcal{H}_n(\sqrt{2\lambda})\,\E[\tau_\lambda^{n/2}]=(L^2/2D)^{n/2}
\end{align*}
whenever this moment is finite, and taking $n=2k$ gives Eq.~\eqref{eq:main}. A finite $k$th moment thus requires $\mathcal{H}_n(\sqrt{2\lambda})>0$ for every $n\le2k$, which holds exactly when $\lambda>\lambda^{(k)}$.
We make this argument rigorous using the following geometry \cite{SM}.

\noindent\textit{Cone geometry}---Convergence of $R_N$ yields only a lower bound on the moments of $T_N$. 
The distribution of $T_N$ has heavy tails at every finite $N$, and we control these tails with geometry. 
The $N$ one-dimensional searchers are a single $N$-dimensional searcher that survives while it stays in the positive orthant, and changing variables removes correlation by mapping the orthant onto a polyhedral cone $C$.
Thus, $T_N$ is the Brownian exit time from $C$, denoted $\tau_C$. 
The geometry of $C$ is quite complicated, but if $\tau_{C_{\rm circ}}$ is the Brownian exit time from a circular cone $C_{\rm circ}$ with the same solid angle as $C$ and whose axis passes through the starting point, then exiting $C_{\rm circ}$ is slower than exiting $C$ \cite{burchard2001, SM},
\begin{equation}
\Prob(\tau_C > t) \le \Prob(\tau_{C_{\rm circ}} > t) \quad \text{for all } t \ge 0.
\label{eq:comparison}
\end{equation}
The bound \eqref{eq:comparison} holds for any cone $C$, and the intuition is that for a fixed solid angle, non-circular cross sections have part of their boundary closer to the Brownian particle's initial location, which offers a shortcut to escape. 

The bound Eq.~\eqref{eq:comparison} controls the tail of $T_N$. Using this control and bounding the moments of $\tau_{C_{\rm circ}}$ makes the argument above rigorous and proves \eqref{eq:main} \cite{SM}.



\noindent\textit{Discussion}---
We showed that useful redundancy requires sufficient individuality. That is, a large group generates exceptional outliers only if its members do not conform too closely. Quantitatively, doubling the independent fraction, $1-\rho\to2(1-\rho)$, has the same effect as squaring the group size, $N\to N^2$. A group of a thousand with $1-\rho=40\%$ thus matches a group of a million with $1-\rho=20\%$. More generally, smaller groups with more individuality can outperform much larger groups which are forced to conform. 

Our results also pin down a crossover predicted for the lamb--lion problem. Consider all predators starting together on one side of the prey, with a prey-to-predator diffusivity ratio $r=\rho/(1-\rho)$. For $1/N\ll r\ll\ln N$, Krapivsky and Redner obtained the decay exponent $\beta$, defined by $\Prob(T_N>t)\propto t^{-\beta}$ as $t\to\infty$, by replacing the closest predator with a deterministic boundary $\sqrt{4(1-\rho)Dt\ln N}$, which is $2\sqrt{\lambda Dt}$ in our notation. They argued for a crossover to the single-searcher exponent $\beta=1/2$ for $r\gg\ln N$~\cite{krapivsky1996}. Prior rigorous results for many predators have concerned equal diffusivities~\cite{bramson1991,kesten1992,li2001capture} or joint limits of time and $N$~\cite{molchan2020}. The crossover at $r$ of order $\ln N$ is our critical scaling, $r\approx\ln N/\lambda$, at which Eq.~\eqref{eq:main} gives every moment of the capture time.


Several extensions of this framework follow directly, while others remain open. The linear change of variables applies to any covariance between searchers. Under a constant drift or a drift linear in position as in an Ornstein--Uhlenbeck process, each searcher's position remains the sum of a shared part and an independent part, so the leading searcher still decomposes into shared noise and individuality. The framework also extends to searchers that diffuse on an interval with a target at each end. In this case, the bounded domain ensures that every moment is finite, and the question is then to quantify the timing error stemming from shared noise. 
It would be more challenging to extend the framework to correlations that depend on searcher separation, which might be natural if (i) searchers move in physical space and share a local environment or (ii) searcher position models an opinion and individuals with similar views draw on the same sources of information.


Shared and individual noise coexist in many processes triggered by first arrivals. For example, in a population of neurons, each membrane potential integrates input that is common to all cells as well as private input~\cite{delarocha2007}. Our results suggest that the common input fraction plays an important role in the speed and reliability of such neural signaling. In finance, valuations depend on both economy-wide fluctuations and firm-specific fluctuations, which are termed systematic and idiosyncratic risk~\cite{vasicek2002}. If a borrower defaults when its assets fall below a threshold, then our results suggest that systematic risk can delay the first default in a large portfolio but make its timing less predictable.


In psychology, a searcher with drift on a finite interval is the celebrated drift--diffusion model of decision-making~\cite{ratcliff2008,bogacz2006}. Groups of decision makers often draw on overlapping information, which correlates their evidence and lowers the accuracy of the first decider~\cite{Stickler2023}. Correlated information can dominate the decisions of large groups, so that small groups often decide most accurately~\cite{kao2014}, much as weakly correlated neurons limit the benefit of pooling~\cite{zohary1994}. Heterogeneity in the agents' parameters can make the first decisions both fast and accurate~\cite{karamched2020}, and social signals can make collective decisions fast and reliable~\cite{kilpatrick2026}. Our results suggest that a large group decides quickly and at a reliable time only if its members are sufficiently independent.

\noindent\textit{Acknowledgments}--- SDL is supported by NSF DMS-2325258 and NSF DMS-2602237. We acknowledge the use of AI tools in the preparation of this work. Claude Opus and ChatGPT 5 were used during the development of the analysis and the numerical simulations, and to check the arguments and suggest revisions. The authors directed these uses, independently verified all derivations and numerical results, and reviewed and rewrote the manuscript and the supplemental material.

\bibliography{library}

@article{vasicek2002,
  author  = {Vasicek, Oldrich},
  title   = {The Distribution of Loan Portfolio Value},
  journal = {Risk},
  volume  = {15},
  number  = {12},
  pages   = {160--162},
  year    = {2002}
}

@article{delarocha2007,
  author  = {de la Rocha, Jaime and Doiron, Brent and Shea-Brown, Eric and
             Josi{\'c}, Kre{\v{s}}imir and Reyes, Alex},
  title   = {Correlation between Neural Spike Trains Increases with Firing Rate},
  journal = {Nature},
  volume  = {448},
  pages   = {802--806},
  year    = {2007},
  doi     = {10.1038/nature06028}
}

@article{tung2025passage,
  title={Passage times of fast inhomogeneous immigration processes},
  author={Tung, Hwai-Ray and Lawley, Sean D},
  journal={Chaos: An Interdisciplinary Journal of Nonlinear Science},
  volume={35},
  number={12},
  year={2025},
  publisher={AIP Publishing}
}

@article{sabatini1999timing,
  author  = {Sabatini, Bernardo L. and Regehr, Wade G.},
  title   = {Timing of Synaptic Transmission},
  journal = {Annual Review of Physiology},
  volume  = {61},
  pages   = {521--542},
  year    = {1999},
  doi     = {10.1146/annurev.physiol.61.1.521}
}

@article{lawley2020universal,
  title={Universal formula for extreme first passage statistics of diffusion},
  author={Lawley, Sean D},
  journal={Physical Review E},
  volume={101},
  number={1},
  pages={012413},
  year={2020},
  publisher={APS}
}

@article{majumdar2020,
  title = {Extreme value statistics of correlated random variables: A pedagogical review},
  volume = {840},
  ISSN = {0370-1573},
  url = {http://dx.doi.org/10.1016/j.physrep.2019.10.005},
  DOI = {10.1016/j.physrep.2019.10.005},
  journal = {Physics Reports},
  publisher = {Elsevier BV},
  author = {Majumdar, Satya N. and Pal, Arnab and Schehr, Grégory},
  year = {2020},
  month = jan,
  pages = {1--32}
}

@article{Hass2024,
  title = {Extreme Diffusion Measures Statistical Fluctuations of the Environment},
  volume = {133},
  ISSN = {1079-7114},
  url = {http://dx.doi.org/10.1103/PhysRevLett.133.267102},
  DOI = {10.1103/physrevlett.133.267102},
  number = {26},
  pages = {267102},
  journal = {Physical Review Letters},
  publisher = {American Physical Society (APS)},
  author = {Hass, Jacob B. and Drillick, Hindy and Corwin, Ivan and Corwin, Eric I.},
  year = {2024},
  month = dec
}

@article{Stickler2023,
  title = {Impact of correlated information on pioneering decisions},
  volume = {5},
  ISSN = {2643-1564},
  url = {http://dx.doi.org/10.1103/PhysRevResearch.5.033020},
  DOI = {10.1103/physrevresearch.5.033020},
  number = {3},
  pages = {033020},
  journal = {Physical Review Research},
  publisher = {American Physical Society (APS)},
  author = {Stickler, Megan and Ott, William and Kilpatrick, Zachary P. and Josi{\'c}, Kre{\v{s}}imir and Karamched, Bhargav R.},
  year = {2023},
  month = jul
}

@article{bnk2010,
  title = {Kinetics of first passage in a cone},
  volume = {43},
  ISSN = {1751-8121},
  url = {http://dx.doi.org/10.1088/1751-8113/43/49/495007},
  DOI = {10.1088/1751-8113/43/49/495007},
  number = {49},
  journal = {Journal of Physics A: Mathematical and Theoretical},
  publisher = {IOP Publishing},
  author = {Ben-Naim, E and Krapivsky, P L},
  year = {2010},
  month = nov,
  pages = {495007}
}

@incollection{bnk2013,
  title = {First Passage in Conical Geometry and Ordering of {Brownian} Particles},
  ISBN = {9789814590297},
  url = {http://dx.doi.org/10.1142/9789814590297_0011},
  DOI = {10.1142/9789814590297_0011},
  booktitle = {First-Passage Phenomena and Their Applications},
  editor = {Metzler, Ralf and Oshanin, Gleb and Redner, Sidney},
  publisher = {World Scientific},
  address = {Singapore},
  author = {Ben-Naim, E. and Krapivsky, P. L.},
  year = {2014},
  month = mar,
  pages = {252--276}
}

@article{husler-reiss,
  title = {Maxima of normal random vectors: Between independence and complete dependence},
  volume = {7},
  ISSN = {0167-7152},
  url = {http://dx.doi.org/10.1016/0167-7152(89)90106-5},
  DOI = {10.1016/0167-7152(89)90106-5},
  number = {4},
  journal = {Statistics \& Probability Letters},
  publisher = {Elsevier BV},
  author = {Hüsler, Jürg and Reiss, Rolf-Dieter},
  year = {1989},
  month = feb,
  pages = {283--286}
}

@article{lawley,
  title = {Distribution of extreme first passage times of diffusion},
  volume = {80},
  ISSN = {1432-1416},
  url = {http://dx.doi.org/10.1007/s00285-020-01496-9},
  DOI = {10.1007/s00285-020-01496-9},
  number = {7},
  journal = {Journal of Mathematical Biology},
  publisher = {Springer Science and Business Media LLC},
  author = {Lawley, Sean D.},
  year = {2020},
  month = apr,
  pages = {2301--2325}
}

@book{Resnick1987extreme,
  title = {Extreme Values, Regular Variation and Point Processes},
  ISBN = {9780387759531},
  ISSN = {2197-1773},
  url = {http://dx.doi.org/10.1007/978-0-387-75953-1},
  DOI = {10.1007/978-0-387-75953-1},
  series = {Applied Probability},
  volume = {4},
  publisher = {Springer New York},
  author = {Resnick, Sidney I.},
  year = {1987}
}

@book{ito-mckean,
  title = {Diffusion Processes and their Sample Paths},
  note = {Reprint of the 1974 edition},
  ISBN = {9783642620256},
  ISSN = {1431-0821},
  url = {http://dx.doi.org/10.1007/978-3-642-62025-6},
  DOI = {10.1007/978-3-642-62025-6},
  series = {Classics in Mathematics},
  publisher = {Springer Berlin Heidelberg},
  author = {Itô, Kiyosi and McKean, Henry P.},
  year = {1996}
}

@article{burchard2001,
  title = {Comparison theorems for exit times},
  volume = {11},
  ISSN = {1016-443X},
  url = {http://dx.doi.org/10.1007/PL00001681},
  DOI = {10.1007/pl00001681},
  number = {4},
  journal = {Geometric and Functional Analysis},
  publisher = {Springer Science and Business Media LLC},
  author = {Burchard, A. and Schmuckenschläger, M.},
  year = {2001},
  month = nov,
  pages = {651--692}
}

@book{gardiner2009,
  title = {Stochastic Methods: A Handbook for the Natural and Social Sciences},
  ISBN = {9783540707127},
  edition = {4},
  series = {Springer Series in Synergetics},
  volume = {13},
  publisher = {Springer Berlin Heidelberg},
  author = {Gardiner, Crispin},
  year = {2009}
}

@book{bressloff2014,
  title = {Stochastic Processes in Cell Biology},
  ISBN = {9783319084886},
  ISSN = {2196-9973},
  url = {http://dx.doi.org/10.1007/978-3-319-08488-6},
  DOI = {10.1007/978-3-319-08488-6},
  series = {Interdisciplinary Applied Mathematics},
  volume = {41},
  publisher = {Springer International Publishing},
  author = {Bressloff, Paul C.},
  year = {2014}
}

@book{leadbetter2012extremes,
  title = {Extremes and Related Properties of Random Sequences and Processes},
  ISBN = {9781461254492},
  ISSN = {0172-7397},
  url = {http://dx.doi.org/10.1007/978-1-4612-5449-2},
  DOI = {10.1007/978-1-4612-5449-2},
  series = {Springer Series in Statistics},
  publisher = {Springer New York},
  author = {Leadbetter, M. R. and Lindgren, Georg and Rootzén, Holger},
  year = {1983}
}

@book{morters2010brownian,
  title = {Brownian Motion},
  ISBN = {9780511750489},
  url = {http://dx.doi.org/10.1017/CBO9780511750489},
  DOI = {10.1017/cbo9780511750489},
  publisher = {Cambridge University Press},
  author = {Mörters, Peter and Peres, Yuval},
  year = {2010}
}

@book{jacobs2010stochastic,
  title = {Stochastic Processes for Physicists: Understanding Noisy Systems},
  ISBN = {9780511815980},
  url = {http://dx.doi.org/10.1017/CBO9780511815980},
  DOI = {10.1017/cbo9780511815980},
  publisher = {Cambridge University Press},
  author = {Jacobs, Kurt},
  year = {2010},
  month = feb
}

@book{whitt2002stochastic,
  title = {Stochastic-Process Limits: An Introduction to Stochastic-Process Limits and Their Application to Queues},
  ISBN = {9780387217482},
  ISSN = {1431-8598},
  url = {http://dx.doi.org/10.1007/b97479},
  DOI = {10.1007/b97479},
  series = {Springer Series in Operations Research and Financial Engineering},
  publisher = {Springer New York},
  author = {Whitt, Ward},
  year = {2002}
}

@book{billingsley2012probability,
  title = {Probability and Measure},
  ISBN = {9781118122372},
  edition = {Anniversary},
  series = {Wiley Series in Probability and Statistics},
  publisher = {Wiley},
  address = {Hoboken, NJ},
  author = {Billingsley, Patrick},
  year = {2012}
}

@article{basnayake2019,
  title = {Fast calcium transients in dendritic spines driven by extreme statistics},
  volume = {17},
  ISSN = {1545-7885},
  url = {http://dx.doi.org/10.1371/journal.pbio.2006202},
  DOI = {10.1371/journal.pbio.2006202},
  number = {6},
  journal = {PLOS Biology},
  publisher = {Public Library of Science (PLoS)},
  author = {Basnayake, Kanishka and Mazaud, David and Bemelmans, Alexis and Rouach, Nathalie and Korkotian, Eduard and Holcman, David},
  year = {2019},
  month = jun,
  pages = {e2006202}
}

@article{meerson2015,
  title = {Mortality, Redundancy, and Diversity in Stochastic Search},
  volume = {114},
  ISSN = {1079-7114},
  url = {http://dx.doi.org/10.1103/PhysRevLett.114.198101},
  DOI = {10.1103/physrevlett.114.198101},
  number = {19},
  pages = {198101},
  journal = {Physical Review Letters},
  publisher = {American Physical Society (APS)},
  author = {Meerson, Baruch and Redner, S.},
  year = {2015},
  month = may
}

@article{weiss1983,
  title = {Order statistics for first passage times in diffusion processes},
  volume = {31},
  ISSN = {1572-9613},
  url = {http://dx.doi.org/10.1007/BF01011582},
  DOI = {10.1007/bf01011582},
  number = {2},
  journal = {Journal of Statistical Physics},
  publisher = {Springer Science and Business Media LLC},
  author = {Weiss, George H. and Shuler, Kurt E. and Lindenberg, Katja},
  year = {1983},
  month = may,
  pages = {255--278}
}

@article{schuss2019,
  title = {Redundancy principle and the role of extreme statistics in molecular and cellular biology},
  volume = {28},
  ISSN = {1571-0645},
  url = {http://dx.doi.org/10.1016/j.plrev.2019.01.001},
  DOI = {10.1016/j.plrev.2019.01.001},
  journal = {Physics of Life Reviews},
  publisher = {Elsevier BV},
  author = {Schuss, Z. and Basnayake, K. and Holcman, D.},
  year = {2019},
  month = mar,
  pages = {52--79}
}

@article{ghusinga2017,
  title = {First-passage time approach to controlling noise in the timing of intracellular events},
  volume = {114},
  ISSN = {1091-6490},
  url = {http://dx.doi.org/10.1073/pnas.1609012114},
  DOI = {10.1073/pnas.1609012114},
  number = {4},
  journal = {Proceedings of the National Academy of Sciences},
  publisher = {National Academy of Sciences},
  author = {Ghusinga, Khem Raj and Dennehy, John J. and Singh, Abhyudai},
  year = {2017},
  month = jan,
  pages = {693--698}
}

@article{elowitz2002,
  title = {Stochastic Gene Expression in a Single Cell},
  volume = {297},
  ISSN = {1095-9203},
  url = {http://dx.doi.org/10.1126/science.1070919},
  DOI = {10.1126/science.1070919},
  number = {5584},
  journal = {Science},
  publisher = {American Association for the Advancement of Science (AAAS)},
  author = {Elowitz, Michael B. and Levine, Arnold J. and Siggia, Eric D. and Swain, Peter S.},
  year = {2002},
  month = aug,
  pages = {1183--1186}
}

@article{swain2002,
  title = {Intrinsic and extrinsic contributions to stochasticity in gene expression},
  volume = {99},
  ISSN = {1091-6490},
  url = {http://dx.doi.org/10.1073/pnas.162041399},
  DOI = {10.1073/pnas.162041399},
  number = {20},
  journal = {Proceedings of the National Academy of Sciences},
  publisher = {National Academy of Sciences},
  author = {Swain, Peter S. and Elowitz, Michael B. and Siggia, Eric D.},
  year = {2002},
  month = sep,
  pages = {12795--12800}
}

@book{redner2001,
  title = {A Guide to First-Passage Processes},
  ISBN = {9780511606014},
  url = {http://dx.doi.org/10.1017/CBO9780511606014},
  DOI = {10.1017/cbo9780511606014},
  publisher = {Cambridge University Press},
  address = {Cambridge},
  author = {Redner, Sidney},
  year = {2001},
  month = aug
}

@misc{SM,
  note = {See Supplemental Material for the circular-cone comparison theorem, the proof of the exact moments, the extension to general sequences $\rho_N$, and details of the Monte Carlo simulations}
}

@article{ratcliff2008,
  title = {The Diffusion Decision Model: Theory and Data for Two-Choice Decision Tasks},
  volume = {20},
  ISSN = {1530-888X},
  url = {http://dx.doi.org/10.1162/neco.2008.12-06-420},
  DOI = {10.1162/neco.2008.12-06-420},
  number = {4},
  journal = {Neural Computation},
  publisher = {MIT Press},
  author = {Ratcliff, Roger and McKoon, Gail},
  year = {2008},
  month = apr,
  pages = {873--922}
}

@misc{kilpatrick2026,
  doi = {10.48550/ARXIV.2608.14965},
  url = {https://arxiv.org/abs/2608.14965},
  author = {Kilpatrick, Zachary P},
  title = {Social Discounting Enables Fast and Reliable Collective Escape},
  publisher = {arXiv},
  howpublished = {arXiv:2608.14965},
  year = {2026},
  copyright = {Creative Commons Attribution 4.0 International}
}

@article{bogacz2006,
  title = {The physics of optimal decision making: A formal analysis of models of performance in two-alternative forced-choice tasks.},
  volume = {113},
  ISSN = {0033-295X},
  url = {http://dx.doi.org/10.1037/0033-295X.113.4.700},
  DOI = {10.1037/0033-295x.113.4.700},
  number = {4},
  journal = {Psychological Review},
  publisher = {American Psychological Association (APA)},
  author = {Bogacz, Rafal and Brown, Eric and Moehlis, Jeff and Holmes, Philip and Cohen, Jonathan D.},
  year = {2006},
  pages = {700--765}
}

@article{karamched2020,
  title = {Heterogeneity Improves Speed and Accuracy in Social Networks},
  volume = {125},
  ISSN = {1079-7114},
  url = {http://dx.doi.org/10.1103/PhysRevLett.125.218302},
  DOI = {10.1103/physrevlett.125.218302},
  number = {21},
  journal = {Physical Review Letters},
  publisher = {American Physical Society (APS)},
  author = {Karamched, Bhargav and Stickler, Megan and Ott, William and Lindner, Benjamin and Kilpatrick, Zachary P. and Josi{\'c}, Kre{\v{s}}imir},
  year = {2020},
  month = nov,
  pages = {218302}
}

@article{linn2024,
  title = {Fast decisions reflect biases; slow decisions do not},
  volume = {110},
  ISSN = {2470-0053},
  url = {http://dx.doi.org/10.1103/PhysRevE.110.024305},
  DOI = {10.1103/physreve.110.024305},
  number = {2},
  journal = {Physical Review E},
  publisher = {American Physical Society (APS)},
  author = {Linn, Samantha and Lawley, Sean D. and Karamched, Bhargav R. and Kilpatrick, Zachary P. and Josi{\'c}, Kre{\v{s}}imir},
  year = {2024},
  month = aug,
  pages = {024305}
}

@article{kao2014,
  title = {Decision accuracy in complex environments is often maximized by small group sizes},
  volume = {281},
  ISSN = {1471-2954},
  url = {http://dx.doi.org/10.1098/rspb.2013.3305},
  DOI = {10.1098/rspb.2013.3305},
  number = {1784},
  journal = {Proceedings of the Royal Society B: Biological Sciences},
  publisher = {The Royal Society},
  author = {Kao, Albert B. and Couzin, Iain D.},
  year = {2014},
  month = jun,
  pages = {20133305}
}

@article{zohary1994,
  title = {Correlated neuronal discharge rate and its implications for psychophysical performance},
  volume = {370},
  ISSN = {1476-4687},
  url = {http://dx.doi.org/10.1038/370140a0},
  DOI = {10.1038/370140a0},
  number = {6485},
  journal = {Nature},
  publisher = {Springer Science and Business Media LLC},
  author = {Zohary, Ehud and Shadlen, Michael N. and Newsome, William T.},
  year = {1994},
  month = jul,
  pages = {140--143}
}

@article{slepian1962,
  title = {The One-Sided Barrier Problem for {Gaussian} Noise},
  volume = {41},
  ISSN = {0005-8580},
  url = {http://dx.doi.org/10.1002/j.1538-7305.1962.tb02419.x},
  DOI = {10.1002/j.1538-7305.1962.tb02419.x},
  number = {2},
  journal = {Bell System Technical Journal},
  publisher = {Institute of Electrical and Electronics Engineers (IEEE)},
  author = {Slepian, David},
  year = {1962},
  month = mar,
  pages = {463--501}
}

@inproceedings{breiman1967,
  title = {First exit times from a square root boundary},
  url = {http://dx.doi.org/10.1525/9780520325340-004},
  DOI = {10.1525/9780520325340-004},
  booktitle = {Proceedings of the Fifth {Berkeley} Symposium on Mathematical Statistics and Probability, Volume 2, Part 2},
  editor = {Le Cam, Lucien M. and Neyman, Jerzy},
  publisher = {University of California Press},
  address = {Berkeley},
  author = {Breiman, Leo},
  year = {1967},
  pages = {9--16}
}

@article{novikov1971,
  title = {On Stopping Times for a {Wiener} Process},
  volume = {16},
  ISSN = {1095-7219},
  url = {http://dx.doi.org/10.1137/1116049},
  DOI = {10.1137/1116049},
  number = {3},
  journal = {Theory of Probability \& Its Applications},
  publisher = {Society for Industrial \& Applied Mathematics (SIAM)},
  author = {Novikov, A. A.},
  year = {1971},
  month = jan,
  pages = {449--456}
}

@article{krapivsky1996,
  title = {Kinetics of a diffusive capture process: lamb besieged by a pride of lions},
  volume = {29},
  ISSN = {1361-6447},
  url = {http://dx.doi.org/10.1088/0305-4470/29/17/011},
  DOI = {10.1088/0305-4470/29/17/011},
  number = {17},
  journal = {Journal of Physics A: Mathematical and General},
  publisher = {IOP Publishing},
  author = {Krapivsky, P L and Redner, S},
  year = {1996},
  month = sep,
  pages = {5347--5357}
}

@article{redner1999lamb,
  title = {Capture of the lamb: Diffusing predators seeking a diffusing prey},
  volume = {67},
  ISSN = {1943-2909},
  url = {http://dx.doi.org/10.1119/1.19115},
  DOI = {10.1119/1.19115},
  number = {12},
  journal = {American Journal of Physics},
  publisher = {American Association of Physics Teachers (AAPT)},
  author = {Redner, S. and Krapivsky, P. L.},
  year = {1999},
  month = dec,
  pages = {1277--1283}
}

@inbook{bramson1991,
  title = {Capture Problems For Coupled Random Walks},
  ISBN = {9781461204596},
  url = {http://dx.doi.org/10.1007/978-1-4612-0459-6_7},
  DOI = {10.1007/978-1-4612-0459-6_7},
  booktitle = {Random Walks, {Brownian} Motion, and Interacting Particle Systems},
  publisher = {Birkhäuser Boston},
  author = {Bramson, Maury and Griffeath, David},
  year = {1991},
  pages = {153--188}
}

@inbook{kesten1992,
  title = {An Absorption Problem for Several {Brownian} motions},
  ISBN = {9781461203810},
  url = {http://dx.doi.org/10.1007/978-1-4612-0381-0_6},
  DOI = {10.1007/978-1-4612-0381-0_6},
  booktitle = {Seminar on Stochastic Processes, 1991},
  publisher = {Birkhäuser Boston},
  author = {Kesten, Harry},
  year = {1992},
  pages = {59--72}
}

@article{li2001capture,
  title = {Capture time of {Brownian} pursuits},
  volume = {121},
  ISSN = {1432-2064},
  url = {http://dx.doi.org/10.1007/PL00008796},
  DOI = {10.1007/pl00008796},
  number = {1},
  journal = {Probability Theory and Related Fields},
  publisher = {Springer Science and Business Media LLC},
  author = {Li, Wenbo V. and Shao, Qi-Man},
  year = {2001},
  month = sep,
  pages = {30--48}
}

@article{molchan2020,
  title = {Leadership Exponent in the Pursuit Problem for {1-D} Random Particles},
  volume = {181},
  ISSN = {1572-9613},
  url = {http://dx.doi.org/10.1007/s10955-020-02614-z},
  DOI = {10.1007/s10955-020-02614-z},
  number = {3},
  journal = {Journal of Statistical Physics},
  publisher = {Springer Science and Business Media LLC},
  author = {Molchan, G.},
  year = {2020},
  month = aug,
  pages = {952--967}
}

\end{document}


\onecolumngrid
\begin{center}
  \textbf{\large Supplemental Material for\\[2pt]
  ``Conformity and Independence in Collective Search''}
  \\[4pt]
{\normalsize
    Josh Satter,$^{1}$
    Alexander Krol,$^{2}$
    Sean D Lawley,$^{3}$
    and Hyunjoong Kim$^{1,*}$
  }\\[4pt]

  {\it $^1$Department of Mathematical Sciences, University of Cincinnati, Cincinnati, OH 45221}\\
  {\it $^2$Department of Electrical and Computer Engineering, Duke University, Durham, NC 27708}\\
  {\it $^3$Department of Mathematics, University of Utah, Salt Lake City, UT 84112}\\
  {$^*$\tt hyunjoong.kim@uc.edu}

\end{center}
\vspace{8pt}

\noindent Equation and figure numbers without the prefix ``S'' refer to the main text.
\vspace{8pt}

\twocolumngrid

\beginsupplement
\setcounter{secnumdepth}{2}

\section{Setup and proof sketch}
\label{app:setup}

Let $Z, V_1,\dots,V_N$ be independent mean-zero Brownian motions with
\begin{align*}
    \Var(\d Z) = 2\rho D\,\d t, \qquad \Var(\d V_n) = 2(1-\rho)D\,\d t,
\end{align*}
and set
\begin{align}
    X_n(t) = L + Z(t) + V_n(t), \qquad n = 1,\dots,N,
    \label{eq:model}
\end{align}
so that $\rho\in[0,1)$ represents the correlation among the searchers. The first passage time of searcher $n$ to the origin and the extreme first passage time (FPT) are
\begin{align*}
    \tau_n = \inf\{t\ge0 : X_n(t)\le 0\}, \qquad T_N = \min_{1\le n\le N}\tau_n.
\end{align*}
Throughout this supplement, we work at the critical scaling with fixed $\lambda \in(0,\infty)$,
\begin{align}
    \rho_N = 1 - \frac{\lambda}{\ln N}.
    \label{eq:scaling}
\end{align}
The following theorem is our main result.
\begin{theorem}\label{thm:main}
Fix $k\in\mathbb{N}$ and $\lambda>0$. Under \eqref{eq:model}--\eqref{eq:scaling},
\begin{align}
    \lim_{N\to\infty}\E\big[T_N^k\big] = \begin{cases}
        \big(\frac{L^2}{2D}\big)^{k}\frac{1}{\mathcal{H}_{2k}(\sqrt{2\lambda})}, & \lambda > \lambda^{(k)},\\
        \infty, & \lambda \leq \lambda^{(k)}.
    \end{cases}
    \label{eq:main}
\end{align}
\end{theorem}
Here, $\mathcal{H}_n$ are the probabilists' Hermite polynomials,
\begin{align}
    \exp\!\left(ux - \tfrac{u^2}{2}\right) = \sum_{n\ge0}\frac{u^n}{n!}\mathcal{H}_n(x),
    \label{eq:hermite-gf}
\end{align}
and 
\begin{align}
    \lambda^{(k)} := \tfrac12 h_{2k}^2,
    \label{eq:lambda-k}
\end{align}
where $h_n$ is the largest root of $\mathcal{H}_n$. Thus, $\lambda>\lambda^{(k)}$ if and only if $\sqrt{2\lambda}>h_{2k}$, in which case $\mathcal{H}_{2k}(\sqrt{2\lambda})>0$. The converse fails for $k\ge2$, because $\mathcal{H}_{2k}$ is also positive between its smaller roots. For example, $\mathcal{H}_4(\sqrt{2\lambda})>0$ for $\lambda<(3-\sqrt6)/2$. The sign of $\mathcal{H}_{2k}$ alone therefore does not decide whether the $k$th moment is finite.

By the monotonicity in $\rho$ proved in Section~\ref{app:monotone}, Theorem~\ref{thm:main} holds for any sequence $\rho_N$ with $(1-\rho_N)\ln N\to\lambda$, not only for \eqref{eq:scaling} (Corollary~\ref{cor:general}).

\begin{proof}[Sketch of proof of Theorem~\ref{thm:main}]

The proof relies on bounding the moments of $T_N$ from above and below. The lower bound (detailed in Section~\ref{app:fastest}) works in the original coordinates and uses the large $N$ behavior of the position of the leading searcher, $R_N(t) := \min_n X_n(t)$.  Specifically, $R_N(t)$ converges in probability as $N\to\infty$ (uniformly on compact time intervals) to a Brownian motion with a time-dependent drift toward the target,
\begin{align}
    R_\lambda(t) := L + \sqrt{2D}\,W_0(t) - 2\sqrt{\lambda Dt},
    \label{eq:Rlambda}
\end{align}
with $W_0$ as constructed in Section~\ref{app:fastest}, 
and therefore $T_N\to\tau_\lambda := \inf\{t \geq 0 : R_\lambda(t) \leq 0\}$ in probability as $N\to\infty$, and Fatou's lemma gives
\begin{align}
    \liminf_{N\to\infty}\E[T_N^k] \ \ge\ \E[\tau_\lambda^k].
    \label{eq:fatou-preview}
\end{align}

The upper bound (detailed in Sections~\ref{app:decorrelation}--\ref{app:cone-moments}) relies on a coordinate change and a geometric argument. A linear change of variables turns the correlated search into an uncorrelated Brownian motion escaping a cone $C\subset\R^N$ (Section~\ref{app:decorrelation}). A comparison theorem bounds the exit moments from any open cone by those of the circular cone of equal cross-sectional area with the unit sphere (Section~\ref{app:domination}). The cross-sectional area is matched at the critical scaling (Section~\ref{app:angle}), and the exit moments of the matched circular cone are bounded by an explicit solution of their moment equations, whose limit is computed in closed form (Section~\ref{app:cone-moments}). The result is
\begin{align*}
    \limsup_{N\to\infty}\E[T_N^k] \ \le\ \limsup_{N\to\infty}\E\big[\tau_{C_\text{circ}}^k\big] < \infty,
\end{align*}
with the right side bounded in closed form. Together with \eqref{eq:fatou-preview}, this makes $\E[\tau_\lambda^k]$ finite, so the Hermite identity of Section \ref{app:fastest} applies and shows that the two bounds coincide (Section \ref{app:proof}).
\end{proof}

\section{Change of variables to remove correlations}
\label{app:decorrelation}

\paragraph{Reduction to a cone.}
Put the coordinates of all $N$ one-dimensional searchers into a single $N$-dimensional vector of positions,
\begin{align*}
    X(t) := (X_1(t),\dots,X_N(t))^\top,
\end{align*}
which (i) starts at $L\mathbf{1}=(L,\dots,L)^\top\in\R^N$ with $\mathbf{1} = (1,\dots,1)^\top\in\R^{N}$, (ii) diffuses in the positive orthant $\R^N_+$, and (iii) exits $\R^N_+$ at time $T_N$. Since $Z$ and $V_1,\dots,V_N$ are independent,
\begin{align*}
    \Var(\d X_n) &= 2D\,\d t, \\
    \Cov(\d X_n, \d X_m) &= 2\rho D\,\d t \quad (n\ne m),
\end{align*}
so $\E[\d X\,\d X^\top] = 2D\Sigma\,\d t$, where $\Sigma$ is the $N\times N$ matrix,
\begin{align*}
    \Sigma = (1-\rho)I + \rho J, \qquad J = \mathbf{1}\mathbf{1}^\top,
\end{align*}
where $I$ denotes the $N\times N$ identity matrix.

\paragraph{Explicit form of $\Sigma^{\pm1/2}$.}

Since $\Sigma=(1-\rho)I+\rho J$ is a multiple of the identity plus $\rho>0$ times $J=\mathbf{1}\mathbf{1}^\top$, the matrix $\Sigma$ has the same eigenspaces as $J$ (at $\rho=0$, we have $\Sigma=I$ and the formulas below hold trivially). These eigenspaces are the line $\mathrm{span}(\mathbf{1})$ (the direction in which all searchers move together) and its orthogonal complement, denoted $\mathbf{1}^\perp$ (which contains the relative motions of the searchers). Define the following two matrices,
\begin{align*}
    P_\parallel := \frac{1}{N}J, \qquad P_\perp := I - P_\parallel,
\end{align*}
which are the orthogonal projectors onto the span of $\mathbf{1}$ (denoted $\mathrm{span}(\mathbf{1})$) and $\mathbf{1}^\perp$ respectively. These projectors satisfy $P_\parallel^2 = P_\parallel$, $P_\perp^2 = P_\perp$, $P_\parallel P_\perp = 0$, and $P_\parallel + P_\perp = I$. Since $J = NP_\parallel$, we can write $\Sigma$ in the following form,
\begin{align*}
    \Sigma = \eta_- P_\perp + \eta_+ P_\parallel,
\end{align*}
with
\begin{align*}
    \eta_- := 1-\rho, \qquad \eta_+ := 1 + (N-1)\rho,
\end{align*}
where $\eta_-$ is the eigenvalue on $\mathbf{1}^\perp$ (multiplicity $N-1$) and $\eta_+$ the eigenvalue along $\mathbf{1}$ (multiplicity $1$). Both eigenvalues are strictly positive for $\rho\in[0,1)$, which confirms that $\Sigma$ is positive definite. Since $P_\perp$ and $P_\parallel$ are orthogonal projectors, any power of $\Sigma$ acts termwise on each eigenspace, so
\begin{align}
    \begin{split}
    \Sigma^{1/2} &= \sqrt{\eta_-}\,P_\perp + \sqrt{\eta_+}\,P_\parallel, \\
    \Sigma^{-1/2} &= \frac{1}{\sqrt{\eta_-}}P_\perp + \frac{1}{\sqrt{\eta_+}}P_\parallel,
    \end{split}
    \label{eq:sigma-half}
\end{align}
and both have strictly positive eigenvalues, confirming these are the (unique) symmetric positive-definite square roots. Expanding $P_\perp$ and $P_\parallel$ back in terms of $I$ and $J$ gives the explicit matrices
\begin{align*}
    \Sigma^{-1/2} = \frac{1}{\sqrt{\eta_-}}I + \frac{1}{N}\left(\frac{1}{\sqrt{\eta_+}} - \frac{1}{\sqrt{\eta_-}}\right)J .
\end{align*}

\paragraph{Uncorrelated coordinates and the cone.}
The survival probability $S(x,t) := \Prob\big(X(s)\in\R^N_+ \text{ for all } s\le t\big)$ satisfies the backward Kolmogorov equation \cite{gardiner2009,bressloff2014}
\begin{align}
    \frac{\partial S}{\partial t} = D\sum_{n,m}\Sigma_{n,m}\frac{\partial^2 S}{\partial x_n\partial x_m}, \qquad x\in\R^N_+,
    \label{eq:pde-x}
\end{align}
with $S = 0$ on $\partial\R^N_+$ and $S(x,0) = 1$. Define the transformed coordinates and process, whose components are uncorrelated,
\begin{align*}
    u := \Sigma^{-1/2}x, \qquad U(t) := \Sigma^{-1/2}X(t) .
\end{align*}
By linearity $\d U = \Sigma^{-1/2}\d X$, so
\begin{align*}
    \E[\d U\,\d U^\top] = 2D\,\Sigma^{-1/2}\Sigma\Sigma^{-1/2}\,\d t = 2D I\,\d t,
\end{align*}
i.e.\ the transformation removes correlation across components, not correlation in time.
Since $P_\parallel\mathbf{1} = \mathbf{1}$ and $P_\perp\mathbf{1} = 0$, \eqref{eq:sigma-half} gives immediately
\begin{align*}
    \Sigma^{-1/2}\mathbf{1} = \frac{1}{\sqrt{\eta_+}}\mathbf{1},
\end{align*}
so that the starting point $u_0 := L\Sigma^{-1/2}\mathbf{1}$ of the transformed process $U$ has length
\begin{align}
    \|u_0\| = \frac{L}{\sqrt{\eta_+}}\|\mathbf{1}\| = L\sqrt{\frac{N}{\eta_+}} .
    \label{eq:u0-norm}
\end{align}
Under the critical scaling \eqref{eq:scaling}, $\eta_+ = N - (N-1)\lambda/\ln N$, hence
\begin{align}
    \lim_{N\to\infty}\|u_0\|^2 = \lim_{N\to\infty}\frac{L^2 N}{\eta_+} = L^2 .
    \label{eq:u0-limit}
\end{align}

We now apply this change of variables to \eqref{eq:pde-x}. Write $u_k = \sum_j(\Sigma^{-1/2})_{k,j}x_j$, so $\partial u_k/\partial x_i = (\Sigma^{-1/2})_{k,i}$. The chain rule implies
\begin{align*}
    \frac{\partial S}{\partial x_i} = \sum_k(\Sigma^{-1/2})_{k,i}\frac{\partial S}{\partial u_k},
\end{align*}
and differentiating again with respect to $x_j$ yields
\begin{align}
    \frac{\partial^2 S}{\partial x_i\partial x_j} = \sum_{k,\ell}(\Sigma^{-1/2})_{k,i}(\Sigma^{-1/2})_{\ell, j}\frac{\partial^2 S}{\partial u_k\partial u_\ell} .
    \label{eq:second-deriv}
\end{align}
Substituting \eqref{eq:second-deriv} into \eqref{eq:pde-x} and changing the order of the sums gives
\begin{align*}
    \frac{\partial S}{\partial t} = D\sum_{k,\ell}\left[\sum_{i,j}(\Sigma^{-1/2})_{k,i}\,\Sigma_{i,j}\,(\Sigma^{-1/2})_{\ell, j}\right]\frac{\partial^2 S}{\partial u_k\partial u_\ell} .
\end{align*}
The bracketed sum is the $(k,\ell)$ entry of $\Sigma^{-1/2}\Sigma\Sigma^{-1/2}$, where we have used that $\Sigma^{-1/2}$ is symmetric. Since $\Sigma = \Sigma^{1/2}\Sigma^{1/2}$ and $\Sigma^{-1/2}\Sigma^{1/2} = I$, the product becomes the identity and the bracket equals $\delta_{k\ell}$. We then obtain the heat equation,
\begin{align*}
    \frac{\partial S_C}{\partial t} = D\sum_k\frac{\partial^2 S_C}{\partial u_k^2}, \qquad u\in C,
\end{align*}
on the cone
\begin{align*}
    C := \Sigma^{-1/2}\R^N_+ = \{u\in\R^N : \Sigma^{1/2}u \in \R^N_+\},
\end{align*}
with $S_C(u,t) = 0$ on $u\in\partial C$ and $S_C(u,0) = 1$. The boundary $\partial C = \Sigma^{-1/2}\partial\R^N_+$ inherits $S = 0$ since $\Sigma^{-1/2}$ is a bijection taking $\partial\R^N_+$ onto $\partial C$.


The set $C$ is a cone with apex at the origin. Indeed, if $u\in C$, say $u = \Sigma^{-1/2}x$ with $x\in\R^N_+$, and $\alpha>0$, then $\alpha x\in\R^N_+$ and $\alpha u = \Sigma^{-1/2}(\alpha x)\in C$ by linearity. Writing
\begin{align*}
    \tau_C := \inf\{t\ge0 : U(t)\notin C\}
\end{align*}
and using that $\Sigma^{-1/2}$ is a bijection, we have that $U(t)\notin C$ if and only if $\Sigma^{-1/2}X(t)\notin\Sigma^{-1/2}\R^N_+$, which is equivalent to $X(t)\notin\R^N_+$. Therefore, $U$ exits $C$ at exactly the time $X$ exits $\R^N_+$. That is, 
\begin{align}
    \begin{split}
    \tau_C &= T_N \quad\text{along every sample path, and thus},\\
    \E[T_N^k] &= \E[\tau_C^k] = k\int_0^\infty t^{k-1}S_C(u_0,t)\,\d t ,
    \end{split}
    \label{eq:tauC-TN}
\end{align}
where the final equality uses integration by parts on the identity that for any nonnegative random variable $Z\ge0$, $\E[Z]=\int_0^\infty \Prob(Z>z)\,\d z$.

\section{The fastest searcher and the lower bound}
\label{app:fastest}

\paragraph{Normalization and the exact drift identity.}

Let $W_0,W_1,W_2,\dots$ be independent standard Brownian motions, and for each $N$ set $Z=\sqrt{2\rho_N D}\,W_0$ and $V_n=-\sqrt{2(1-\rho_N)D}\,W_n$. This puts the model \eqref{eq:model} on a single probability space for every $N$. Then
$\min_{1\le n\le N}V_n(t)=-\sqrt{2(1-\rho_N)D}\,\max_{1\le n\le N}W_n(t)$. If we
define $a_N=\sqrt{2\ln N}$, then
\begin{align*}
    (1-\rho_N)a_N^2 = \frac{\lambda}{\ln N}(2\ln N) = 2\lambda
    \quad\text{for every $N>e^{\lambda}$},
\end{align*}
and thus $\sqrt{2(1-\rho_N)D}\,a_N = 2\sqrt{\lambda D}$. Since $Z$ is common to every searcher, it factors out of the minimum, and if we define $\mathcal{W}_N(t) := \max_{1\le n\le N} W_n(t)/a_N$, then we obtain the exact decomposition of the position of the leading searcher,
\begin{align}
    \begin{split}
    R_N(t) &:= \min_{1\le n\le N}X_n(t) \\
    &= L + \sqrt{2\rho_N D}\,W_0(t) - 2\sqrt{\lambda D}\,\mathcal{W}_N(t) .
    \end{split}
    \label{eq:RN-exact}
\end{align}

\paragraph{Uniform convergence of the running maximum.}

We now prove the following convergence in probability (denoted ``$\xrightarrow{P}$'') as $N\to\infty$ for every $T>0$,
\begin{align}
    \sup_{0\le t\le T}\big|\mathcal{W}_N(t) - \sqrt t\big| \xrightarrow{P} 0\quad\text{as }N\to\infty.
    \label{eq:claim-limit}
\end{align}
At each fixed $t\ge0$, we have the following equality in distribution (denoted ``$\overset{d}{=}$''),
\begin{align*}
    \max_n W_n(t)\overset{d}{=}\sqrt t\,G_N,
\end{align*}
where $G_N$ is the maximum of $N$ independent and identically distributed standard normal random variables. It is classical that $G_N/a_N\xrightarrow{P}1$ \cite{Resnick1987extreme,leadbetter2012extremes}, and thus $\mathcal{W}_N(t)\xrightarrow{P}\sqrt t$ at each fixed $t\ge0$. This pointwise convergence can be strengthened to uniform convergence by a chaining argument. Fix $\delta>0$ and partition $[0,T]$ into $K = \lceil T/\delta\rceil$ blocks of width at most $\delta$, with grid points $t_0 = 0 < t_1 < \dots < t_K$. Define the largest oscillation of any path within a block by
\begin{align*}
    \mathrm{Osc}_N(\delta) := \max_{n\le N}\max_{k\le K}\sup_{s\in[t_{k-1},t_k]}|W_n(s) - W_n(t_{k-1})| .
\end{align*}
Fix one path $n\le N$ and one block $[t_{k-1},t_k]$ of length $\delta_k\le\delta$. Since Brownian increments are stationary, $\{W_n(t_{k-1}+u) - W_n(t_{k-1})\}_{u\ge0}$ is itself a standard Brownian motion starting at $0$, and thus
\begin{align*}
    \sup_{s\in[t_{k-1},t_k]}|W_n(s) - W_n(t_{k-1})| \overset{d}{=} \sup_{u\in[0,\delta_k]}|W(u)|,
\end{align*}
for a standard Brownian motion $W$. By the reflection principle \cite{morters2010brownian,jacobs2010stochastic}, we have that for $x>0$,
\begin{align*}
    \Prob\left[\sup_{u\le\delta_k}W(u) > x\right] = 2\,\Prob[W(\delta_k)>x] = 2\,\Prob\!\left[\zeta > \tfrac{x}{\sqrt{\delta_k}}\right]
\end{align*}
for $\zeta$ a standard normal random variable. By symmetry, the same bound holds for $\Prob[\inf_{u\le\delta_k}W(u)<-x]$. A union bound over these two events, together with the Gaussian tail estimate $\Prob(\zeta>z)\le e^{-z^2/2}$, gives
\begin{align*}
    \Prob\left[\sup_{u\le\delta_k}|W(u)| > x\right] &\leq 4\,\Prob\!\left[\zeta>\tfrac{x}{\sqrt{\delta_k}}\right] \\
    &\le 4e^{-x^2/(2\delta_k)} \le 4e^{-x^2/(2\delta)},
\end{align*}
where the final inequality uses $\delta_k\le\delta$. Since $\mathrm{Osc}_N(\delta)$ is the maximum of $NK$ such quantities, a union bound yields that for every $x>0$,
\begin{align}
    \Prob[\mathrm{Osc}_N(\delta)>x] \le 4NK\,e^{-x^2/(2\delta)} .
    \label{eq:union}
\end{align}
Setting $x = 2a_N\sqrt\delta$ and using $a_N = \sqrt{2\ln N}$ yields
\begin{align*}
    \frac{x^2}{2\delta} = 2a_N^2 = 4\ln N,
\end{align*}
and thus $e^{-x^2/(2\delta)} = N^{-4}$, and \eqref{eq:union} becomes
\begin{align*}
    \Prob\!\left[\mathrm{Osc}_N(\delta) > 2a_N\sqrt\delta\right] \le 4KN^{-3} \to 0\quad\text{as }N\to\infty,
\end{align*}
with $\delta$ (and hence $K$) held fixed. Since $\max_n W_n(t)$ changes by at most $\mathrm{Osc}_N(\delta)$ within a block, we obtain the inequality
\begin{align*}
    \sup_{t\le T}\big|\mathcal{W}_N(t) - \mathcal{W}_N(t_{\mathcal{K}(t)-1})\big| \le \frac{\mathrm{Osc}_N(\delta)}{a_N},
\end{align*}
where $\mathcal{K}(t) := \min\{1\leq k\le K : t\le t_k\}$, and thus the triangle inequality gives
\begin{align*}
    \sup_{0\le t\le T}\big|\mathcal{W}_N(t) - \sqrt t\big| &\le \frac{\mathrm{Osc}_N(\delta)}{a_N} + \max_{k\le K}\big|\mathcal{W}_N(t_k) - \sqrt{t_k}\big| \\
    &\quad + \sqrt\delta .
\end{align*}
The middle term is a maximum error over a finite grid, so it converges to zero in probability by the pointwise statement and a finite union bound. Fixing $\varepsilon>0$, choosing $\delta$ with $\sqrt\delta<\varepsilon/3$, and letting $N\to\infty$ with $\delta$ fixed, both remaining terms are controlled with probability tending to one. Hence, for every $\varepsilon>0$, 
\begin{align*}
    \lim_{N\to\infty}\Prob\left[\sup_{t\le T}\big|\mathcal{W}_N(t)-\sqrt t\big| > \varepsilon\right] = 0,
\end{align*}
which proves \eqref{eq:claim-limit}.

\paragraph{From process convergence to hitting-time convergence.}

Combining \eqref{eq:RN-exact} with \eqref{eq:claim-limit}, and using $\rho_N \to 1$, yields that for every $T>0$,
\begin{align}
    \sup_{t\le T}|R_N(t) - R_\lambda(t)| \xrightarrow{P} 0,
    \label{eq:unif-conv}
\end{align}
where $R_\lambda$ is defined in \eqref{eq:Rlambda}. Since $R_N(t)$ converges to $R_\lambda(t)$, it is natural to expect that the hitting time of $R_N(t)$ converges to the hitting time of $R_\lambda(t)$. We now prove this.

Fix a time $T > 0$ and define the truncated hitting map $\mathcal{T}_T : \mathcal{C}[0,T] \to [0,T]$ by
\begin{align*}
    \mathcal{T}_T(f) := \inf \{ t \in [0,T] : f(t) < 0\} \wedge T, \quad \inf \emptyset := \infty.
\end{align*}
where $\wedge$ denotes the minimum. 
In words, $\mathcal{T}_T$ takes a continuous function of time $f(t)$ and either (i) returns the earliest time $t\in[0,T]$ that $f(t)<0$ or (ii) returns $T$ if $f(t)\ge0$ for all $t\in[0,T]$.

We say that $f$ crosses $0$ \emph{strictly} at $t_0$ if $f(t)>0$ on $[0,t_0)$ and $f$ takes negative values in $(t_0, t_0 + \varepsilon)$ for  $\varepsilon>0$, which rules out $f$ merely touching $0$ tangentially. 
The map $\mathcal{T}_T$ is continuous, in the uniform norm, at every $f$ that either is positive on $[0,T]$ or crosses $0$ strictly at some $t_0 < T$ \cite{whitt2002stochastic,billingsley2012probability}. 
Almost surely, the restriction of $R_\lambda$ to $[0,T]$ is such a path. Indeed $R_\lambda$ crosses $0$ strictly at $\tau_\lambda$ by the strong Markov property of $W_0$ at $\tau_\lambda$, because a Brownian path that reaches a level goes below it immediately and the drift of $R_\lambda$ is decreasing, and $\mathbb{P}(\tau_\lambda = T) \leq \mathbb{P}(R_\lambda(T) = 0) = 0$. 
By \eqref{eq:unif-conv} and the continuous mapping theorem,
\begin{align}
    T_N \wedge T = \mathcal{T}_T(R_N) \xrightarrow{P} \mathcal{T}_T(R_\lambda) = \tau_\lambda \wedge T,
    \label{eq:hit-conv-trunc}
\end{align}
where $T_N \wedge T$, with $T_N = \inf\{t : R_N(t)\le0\}$, coincides with $\mathcal{T}_T(R_N)$ almost surely, since a Brownian path that reaches $0$ goes below $0$ immediately afterwards. 

It remains to remove the truncation. Since $R_\lambda (t) \leq L + \sqrt{2D}W_0(t)$, we have $\tau_\lambda < \infty$ almost surely.
For fixed $\delta >0$ and $\varepsilon>0$, we can choose sufficiently large $T > \delta$ so that 
\begin{align*}
    \mathbb{P}(\tau_\lambda \geq T - \delta) < \varepsilon/2,
\end{align*}
since $\tau_\lambda < \infty$ almost surely. For this fixed value of $T>0$, the truncated convergence in \eqref{eq:hit-conv-trunc} gives
\begin{align*}
    \mathbb{P}(|T_N \wedge T - \tau_\lambda \wedge T| > \delta) < \varepsilon/2, 
\end{align*}
for all sufficiently large $N$. Suppose that neither event occurs, that is, $\tau_\lambda < T - \delta$ and $|T_N \wedge T - \tau_\lambda \wedge T| \leq \delta$. Then $\tau_\lambda \wedge T = \tau_\lambda$ and $T_N \wedge T \leq \tau_\lambda + \delta < T$, so $T_N \wedge T = T_N$ and $|T_N - \tau_\lambda | \leq \delta$. Therefore, for all sufficiently large $N$,
\begin{align*}
    &\mathbb{P}(|T_N - \tau_\lambda| > \delta ) \\
    &\quad \leq \mathbb{P}(\tau_\lambda \geq T - \delta) + \mathbb{P}(|T_N \wedge T - \tau_\lambda \wedge T| > \delta) < \varepsilon.
\end{align*}
Since $\varepsilon>0$ was arbitrary, we have the following convergence in probability as $N\to\infty$,
\begin{align}
    T_N \xrightarrow{P} \tau_\lambda\quad\text{as }N\to\infty.
    \label{eq:hit-conv}
\end{align}
Hence, taking the $k$th power yields $T_N^k\xrightarrow{P}\tau_\lambda^k$ for every $k$. Since $T_N^k\ge0$, Fatou's lemma (which holds under convergence in probability by passing to an almost surely convergent subsequence), gives
\begin{align}
    \liminf_{N\to\infty}\E[T_N^k] \ \ge\ \E[\tau_\lambda^k] .
    \label{eq:fatou}
\end{align}

\paragraph{General sequences.}
The convergences \eqref{eq:unif-conv} and \eqref{eq:hit-conv}, and the bound \eqref{eq:fatou}, hold for any sequence $\rho_N$ with $\lambda_N := (1-\rho_N)\ln N\to\lambda\in(0,\infty)$, not only for \eqref{eq:scaling}. Indeed, $(1-\rho_N)a_N^2 = 2\lambda_N$, so \eqref{eq:RN-exact} holds with $\lambda_N$ in place of $\lambda$, and for all large $N$
\begin{align*}
    \sup_{t\le T}|R_N(t)-R_\lambda(t)|
    &\le \sqrt{2D}\,\big(1-\sqrt{\rho_N}\big)\sup_{t\le T}|W_0(t)| \\
    &\quad + 2\sqrt{D}\,\big|\sqrt{\lambda_N}-\sqrt{\lambda}\big|\sup_{t\le T}|\mathcal{W}_N(t)| \\
    &\quad + 2\sqrt{\lambda D}\,\sup_{t\le T}\big|\mathcal{W}_N(t)-\sqrt t\big| .
\end{align*}
The first term tends to zero almost surely because $\rho_N\to1$. The second tends to zero in probability because its prefactor is deterministic and tends to zero, while $\sup_{t\le T}|\mathcal{W}_N(t)|\to\sqrt T$ in probability by \eqref{eq:claim-limit}. The third is \eqref{eq:claim-limit}. The rest of the argument does not use \eqref{eq:scaling}. Only this lower half extends directly; the moment limit for general sequences is Corollary~\ref{cor:general}.

\paragraph{Moments of the limiting first passage time.}

Set $c := \sqrt{2\lambda}$, $t_L := L^2/(2D)$, and $B(s) := -W_0(t_Ls)/\sqrt{t_L}$, which is a standard Brownian motion. Then $R_\lambda(t_Ls) = L\big(1-B(s)-c\sqrt s\big)$, so $R_\lambda$ reaches $0$ exactly when $B(s)+c\sqrt s$ reaches $1$, and
\begin{align}
    \tau_\lambda = t_L\,\sigma_c, \quad \sigma_c := \inf\{s>0 : B(s) + c\sqrt s = 1\} ,
    \label{eq:sigma-c}
\end{align}
and only the prefactor depends on $L$ and $D$. For $\theta>0$, define
\begin{align*}
    M^\theta_s = \exp\Big(\theta B(s) - \frac{\theta^2}{2}s\Big) .
\end{align*}
For $s < \sigma_c$, the path lies below the boundary, $B(s) < 1 - c\sqrt s \le 1$, and thus $M^\theta_s\le e^\theta$. The stopped martingale is therefore bounded (and thus uniformly integrable), and optional stopping therefore gives $\E[M^\theta_{\sigma_c}] = \E[M_0^\theta] = 1$. Using $B(\sigma_c) = 1 - c\sqrt{\sigma_c}$, we have
\begin{align*}
    \E\big[\exp\big(-\theta c\sqrt{\sigma_c} - \tfrac{\theta^2}{2}\sigma_c\big)\big] = e^{-\theta}, \qquad \theta>0 .
\end{align*}

Only finitely many moments of $\sigma_c$ are finite, and thus we differentiate the identity above finitely many times instead of expanding it as a series. Fix $n\ge1$ with $\E[\sigma_c^{n/2}]<\infty$. 
By Jensen's inequality, we have that
\begin{align}
    \E[\sigma_c^{m/2}] \leq \Big(\E[\sigma_c^{n/2}]\Big)^{m/n}, \quad m \leq n,
    \label{eq:jensen}
\end{align}
and thus every lower half-moment is also finite.
The integrand of the identity above is $f(\theta\sqrt{\sigma_c})$ with
\begin{align*}
    f(w) := \exp\!\Big(-cw-\tfrac{w^2}{2}\Big) = \sum_{m\ge0}\frac{(-w)^m}{m!}\mathcal{H}_m(c),
\end{align*}
where the expansion is \eqref{eq:hermite-gf} at $x=c$ and $u=-w$. The chain rule implies that for every $m \geq 1$,
\begin{align*}
    \frac{\d^m}{\d\theta^m}f(\theta\sqrt{\sigma_c}) &= \sigma_c^{m/2}\,f^{(m)}(\theta\sqrt{\sigma_c}), \\
    f^{(m)}(0) &= (-1)^m\mathcal{H}_m(c).
\end{align*}
Since the $m$th derivative $f^{(m)}$ is a polynomial times $f$, it is bounded on $[0,\infty)$ by some $m$-dependent constant which we denote $K_m$. The $m$th derivative of the integrand is therefore bounded by $K_m\sigma_c^{m/2}$ uniformly in $\theta\ge0$, and this bound is integrable for every $m < n$ by \eqref{eq:jensen}. By the Lebesgue dominated convergence theorem, differentiating under the expectation $n$ times yields
\begin{align*}
    (-1)^n e^{-\theta} = \mathbb{E} \left[\sigma_c^{n/2} f^{(n)}(\theta \sqrt{\sigma_c})\right], \quad \theta > 0,
\end{align*}
Taking $\theta \to 0$ inside the expectation and canceling the common factor of $(-1)^n$ yields
\begin{align*}
    \mathcal{H}_n(c)\,\E[\sigma_c^{n/2}]=1.
\end{align*}
Undoing the scaling \eqref{eq:sigma-c}, we have that 
\begin{align}
    \E\big[\tau_\lambda^{n/2}\big] = \left(\frac{L^2}{2D}\right)^{n/2}\frac{1}{\mathcal{H}_n(\sqrt{2\lambda})} \quad\text{if }\mathbb{E}[\tau_\lambda^{n/2}] < \infty.
    \label{eq:half-moments}
\end{align}
Setting $n = 2k$ gives the formula in \eqref{eq:main} in the case $\lambda>\lambda^{(k)}$ if we assume that $\mathbb{E}[\tau_\lambda^{n/2}] < \infty$ for $\lambda>\lambda^{(k)}$.

Since $\E\big[\tau_\lambda^{n/2}\big]>0$, the relation \eqref{eq:half-moments} implies that $\mathcal{H}_n(c)>0$ whenever $\E[\sigma_c^{n/2}]$ is finite. 
By \eqref{eq:jensen}, finiteness at order $n$ implies finiteness at every lower order $m < n$. Thus, finiteness at order $n$ requires $\mathcal{H}_{m}(c) > 0$ for all $m \leq n$, not just at $n$. This condition holds exactly when $c > h_n$. If $c>h_n$, then $c>h_m$ for every $m\le n$, because the largest roots increase in $m$, $h_1< h_2 < \cdots < h_n$, and each $\mathcal{H}_{m}$ is positive beyond its largest root. Conversely, if $0<c\le h_n$, then, since $h_1=0$, there is an $m\in\{2,\dots,n\}$ with $h_{m-1}<c\le h_m$. The roots of $\mathcal{H}_{m-1}$ and $\mathcal{H}_m$ interlace, and thus the second-largest root of $\mathcal{H}_m$ lies below $h_{m-1}$. Therefore, $\mathcal{H}_m$ is strictly negative in the interval $(h_{m-1},h_m)$, which implies $\mathcal{H}_m(c)\le0$. Therefore, we have that $\E[\tau_\lambda^k ] = \infty$ whenever $\lambda \leq \lambda^{(k)}$, where $\lambda^{(k)}$ is in \eqref{eq:lambda-k}.

Summarizing up to this point, we have proven the divergence in the formula \eqref{eq:main} for the case $\lambda\le\lambda^{(k)}$, and we have proven the formula \eqref{eq:main} for the case $\lambda>\lambda^{(k)}$ if we assume that $\mathbb{E}[\tau_\lambda^{n/2}] < \infty$ for $\lambda>\lambda^{(k)}$. We prove that $\mathbb{E}[\tau_\lambda^{n/2}] < \infty$ for $\lambda>\lambda^{(k)}$ in Section~\ref{app:proof} by combining \eqref{eq:fatou} with the upper bound of Sections~\ref{app:domination}-\ref{app:cone-moments}.

\section{Comparison with the circular cone}
\label{app:domination}

The simplest way to obtain an upper bound on the exit time $\tau_C$ from the cone $C$ would be to enclose $C$ in some circular cone $C'$ and use known estimates of the exit time $\tau_{C'}$ from circular cones. If $C\subset C'$, then the process cannot exit $C'$ before it exits $C$, so $\tau_C\le\tau_{C'}$ along every path, and every moment of $\tau_C$ is bounded by the corresponding moment of $\tau_{C'}$. However, this argument fails because of the ``spiked'' geometry of $C$.

To see this, decompose $u = u_\parallel \omega + u_\perp$ along $\omega = \mathbf{1}/\sqrt{N}$. By \eqref{eq:sigma-half}, $\Sigma^{1/2}u = \sqrt{\eta_-}u_\perp + \sqrt{\eta_+} u_\parallel \omega$, so the condition $\Sigma^{1/2} u \in \mathbb{R}_+^N$ reads $\sqrt{\eta_-} (u_\perp)_n + \sqrt{\eta_+/N} u_\parallel \geq 0$ for every $n$. That is,
\begin{align} \label{eq:cone-explicit}
    C = \Big\{u\in\R^N : \min_{1\le n\le N}(u_\perp)_n \ \ge\ -\sqrt{\frac{\eta_+}{\eta_- N}} \,u_\parallel\Big\}.
\end{align}
A point lies in $C$ when its smallest perpendicular coordinate is sufficiently large, but a point lies in a circular cone when its norm $\|u_\perp\|$ is sufficiently small. For example, take $u_\perp$ with one coordinate equal to $M$ and the remaining $N-1$ coordinates equal to $-M/(N-1)$. Its smallest coordinate is $-M/(N-1)$, so \eqref{eq:cone-explicit} is satisfied as soon as $M \leq (N-1) \sqrt{\eta_+/(\eta_-N)} u_\parallel$, while $\|u_\perp\| \approx M$ is large. The cone $C$ thus carries $N$ thin protrusions reaching far from the axis (i.e.\ ``spikes''), and any circular cone containing all of them must open almost to a half space, whose exit time has infinite mean.

In light of these ``spikes'' in $C$, we develop an argument that does not depend on the shape of $C$. In particular, we show that the exit moments of an arbitrary cone are bounded by those of the circular cone of the same cross-sectional area.

Recall that a cone is defined only by direction. That is, a point $u$ is in $C$ if and only if its direction $u/\|u\|$ lies in the cross section $\Omega := C\cap S^{N-1}$ (where $S^{N-1}$ is the unit sphere embedded in $\R^N$), which is the set of directions contained in $C$. Write $\omega := u_0/\|u_0\|$ for the starting direction and
\begin{align*}
    \Phi(C) := \frac{|\Omega|}{|S^{N-1}|}
\end{align*}
for the fraction of the unit sphere that intersects $C$, where $|\cdot|$ denotes the $(N-1)$-dimensional surface measure on $S^{N-1}$. Let $C_\text{circ}$ be the circular cone with axis through $u_0$ and the same cross-sectional area, $\Phi(C_\text{circ}) = \Phi(C)$. Equivalently, $C_\text{circ}$ is the circular cone whose cross section is the geodesic cap of the same $(N-1)$-dimensional area as $\Omega$.

Among all cones with the same cross-sectional area, it turns out that the circular cone makes escape hardest at every time $t$. This intuitive result is not merely on average or in the long-time limit, but rather holds in probability at all times. That is, if $S_C(u_0,t)=\Prob(\tau_C>t)$ and $S_{C_\text{circ}}(u_0,t)=\Prob(\tau_{C_\text{circ}}>t)$ where we have conditioned that the process starts at $u_0$, then we prove that
\begin{align}
    S_C(u_0,t) \le S_{C_\text{circ}}(u_0,t) \quad\text{for all } t\ge0,
    \label{eq:domination}
\end{align}
Therefore, it follows immediately from \eqref{eq:tauC-TN} that the moments are bounded accordingly,
\begin{align}
    \E[\tau_C^k] \le \E[\tau_{C_\text{circ}}^k], \qquad k = 1,2,\dots
    \label{eq:mean-domination}
\end{align}
for the Brownian motion $U$ started at $u_0$.
This bound holds for every open cone $C$. The comparison cone is pinned down entirely by matching cross-sectional area and passing its axis through $\omega$.

To prove \eqref{eq:domination}, we decompose the Brownian motion $U(t)\in\R^N$ into its length and angle,
\begin{align*}
    \ell(t) := \|U(t)\|, \qquad \Theta(t) := \frac{U(t)}{\|U(t)\|} .
\end{align*}
Since $U$ has generator $D\Delta$, the evolution of $\ell$ and $\Theta$ is governed entirely by how $D\Delta$ acts on these coordinates, so write the Laplacian in polar form,
\begin{align}
    \Delta = \underbrace{\partial_r^2 + \frac{N-1}{r}\partial_r}_{\text{radial}} + \underbrace{\frac{1}{r^2}\Delta_\text{sph}}_{\text{angular}},
    \label{eq:polar-laplacian}
\end{align}
where $\Delta_\text{sph}$ is the Laplace--Beltrami operator on $S^{N-1}$. The radial part is exactly the generator of a Bessel process, and the angular part is $\Delta_{\rm{sph}}$ acting at the state-dependent rate $1/r^2$. Thus $\ell(t)$ is a Bessel process. Note that $\Theta(t)$ is not itself a spherical Brownian motion, but it instead inherits the rate $D/r^2$. We can correct this by defining the following clock,
\begin{align}
    \sigma(t) = \int_0^t\frac{D\,\d s}{[\ell(s)]^2},
    \label{eq:clock}
\end{align}
which turns the angle into $\Theta(t) = Y(\sigma(t))$, where $Y(\xi)$ is the diffusion on $S^{N-1}$ with generator $\Delta_\text{sph}$ and $Y(0) = \omega$, independent of $\ell$ \cite{ito-mckean}. 
With this normalization, $Y$ is a spherical Brownian motion (run at twice the standard speed, since if Brownian motion on the sphere is instead normalized to have generator $\tfrac12\Delta_{\rm{sph}}$, the clock acquires a factor of $2$). 

Because a cone depends only on direction, the first passage event in $C$ is the same as first passage event of direction in $\Omega$ under the clock \eqref{eq:clock}. Writing
\begin{align*}
    q_\Omega(s) := \Prob\big[Y(\xi)\in\Omega \text{ for all } \xi\in[0,s] \mid Y(0) = \omega\big]
\end{align*}
and averaging over the independent radial path gives
\begin{align}
    \begin{split}
    S_C(u_0,t) &= \E\big[q_\Omega(\sigma(t))\,\big|\,\ell(0) = \|u_0\|\big],
    \\
    S_{C_\text{circ}}(u_0,t) &= \E\big[q_{\Omega_\text{circ}}(\sigma(t))\,\big|\,\ell(0) = \|u_0\|\big],
    \end{split}
    \label{eq:reduction}
\end{align}
with $\Omega_\text{circ} := C_\text{circ}\cap S^{N-1}$. Since $C$ and $C_\text{circ}$ share apex and starting point, and hence the same radial path and clock, the two survival curves in \eqref{eq:reduction} are the same average of the same random clock value, differing only through the cross section. Proving \eqref{eq:domination} therefore reduces to proving that
\begin{align}\label{eq:relawant}
    q_\Omega(s)\le q_{\Omega_\text{circ}}(s)\quad\text{for every fixed }s>0.
\end{align}

The inequality \eqref{eq:relawant} is intuitive. The spherical cap $\Omega_\text{circ}$ is the unique region of its area whose entire boundary stays at least a fixed angular distance from $\omega$. Any other region of the same area must have part of its boundary come closer to $\omega$ somewhere, which provides a shortcut to escape. This intuitive argument was made rigorous by Burchard and Schmuckenschl\"ager \cite{burchard2001}. For $A\subset S^{N-1}$ and $y\in A$,  define
\begin{align*}
    q_A(s,y) := \Prob[Y(\xi)\in A \text{ for all } \xi\in[0,s] \mid Y(0) = y],
\end{align*}
so that $q_A(s) = q_A(s,\omega)$ matches the notation of \eqref{eq:reduction}. Burchard and Schmuckenschl\"ager \cite[Theorem~1, Eq.~(1.7)]{burchard2001} showed that, on a sphere of any dimension, among all Borel sets $A$ of a given area, 
\begin{align*}
    \sup_{y\in A}q_A(s,y) \le q_{A_\text{circ}}(s,c),\quad\text{ for all }s\ge0,
\end{align*}
where $A_\text{circ}$ is the cross section of a circular cone of the same area $\Phi(A)$, centered at any $c\in S^{N-1}$ (note that rotational symmetry ensures that survival from the center of a cap does not depend on where the cap is). Since the starting point is interior to $C$, we have that $\omega\in\Omega$, and thus $q_\Omega(s) = q_\Omega(s,\omega)$ is an instance with $A = \Omega$ and the cap $\Omega_\text{circ}$ centered at $\omega$, i.e.\ 
\begin{align*}
    q_\Omega(s) = q_\Omega(s,\omega) \le \sup_{y\in\Omega}q_\Omega(s,y) \le q_{\Omega_\text{circ}}(s,\omega) = q_{\Omega_\text{circ}}(s) .
\end{align*}
This proves the bound on survival probabilities in \eqref{eq:domination}, which immediately implies the bound on moments in \eqref{eq:mean-domination}. 

\section{Asymptotics of the matching angle}
\label{app:angle}

We now prove that at the critical scaling in \eqref{eq:scaling}, we have that
\begin{align}
    \lim_{N\to\infty}\sqrt N\cos\alpha_N = \sqrt{2\lambda},
    \label{eq:alpha-asymp}
\end{align}
where $\alpha_N$ is the half-angle of the circular cone matching the cross-sectional area of $C$. That is, $\alpha_N$ is defined by
\begin{align}
    \Phi_\text{cap}(\alpha_N,N) = \Phi(C) ,
    \label{eq:matching}
\end{align}
where $\Phi_{\rm cap}(\alpha,N)$ denotes the fraction of $S^{N-1}$ covered by a geodesic cap of angular radius $\alpha$, that is, the value of $\Phi$ for any circular cone of half-angle $\alpha$.

We begin by identifying the limit of $\Phi(C)$. If $g\sim\mathcal{N}(0,I)$ then $g\in C$ if and only if $h := \Sigma^{1/2}g\in\R^N_+$, where $h$ has distribution $h\sim\mathcal{N}(0,\Sigma)$. This event depends only on the signs of the components of $h$, so $\Phi(C) = \Prob[h_1>0,\dots,h_N>0]$ is a function of $N$ and $\rho_N$ alone. 
We claim that, under \eqref{eq:scaling}, for every $\lambda>0$,
\begin{align}
    \lim_{N\to\infty}\Phi(C) = \tfrac12\erfc(\sqrt\lambda) \in (0,\tfrac12) .
    \label{eq:hr}
\end{align}
The scaling \eqref{eq:scaling} is that of H\"usler and Reiss \cite{husler-reiss}, but their theorem concerns the maxima of independent Gaussian vectors of fixed dimension, whereas here the dimension of $h$ grows with $N$. We therefore prove \eqref{eq:hr} directly. Let the components of $h$ be
\begin{align*}
    h_n = \sqrt{\rho_N} G_0 + \sqrt{1 - \rho_N} G_n, \quad n = 1,\cdots, N,
\end{align*}
with $G_0,G_1,\cdots,G_N$ independent standard normal variables, so that $h$ has the desired distribution, $h \sim \mathcal{N}(0,\Sigma)$. Then,
\begin{align*}
    \min_{1 \leq n \leq N}h_n = \sqrt{\rho_N} G_0 - \sqrt{1-\rho_N} \max_{1\leq n \leq N} (-G_n).
\end{align*}
As in Section~\ref{app:fastest}, $\max_n (-G_n)/a_N \to 1$ in probability with $a_N = \sqrt{2\ln N}$, and $\sqrt{1-\rho_N} a_N = \sqrt{2\lambda}$ for every $N$. Since $\rho_N \to 1$, it follows that $\min_n h_n \to G_0 - \sqrt{2\lambda}$ in probability. The limit has a continuous distribution, and therefore
\begin{align*}
    \Phi(C) &= \mathbb{P}\left[\min_{1 \leq n \leq N} h_n > 0\right] \\
    &\longrightarrow \mathbb{P}[G_0 - \sqrt{2\lambda} > 0] = \frac{1}{2}\erfc (\sqrt{\lambda}),
\end{align*}
which is \eqref{eq:hr}.
Since $\Phi_\text{cap}(\alpha,N)$ is strictly increasing in $\alpha$, \eqref{eq:matching} determines $\alpha_N$ uniquely.

We next locate the scale at which $\cos\alpha_N$ vanishes. For fixed $\alpha<\pi/2$, concentration of measure on $S^{N-1}$ forces $\Phi_\text{cap}(\alpha,N)\to0$, whereas by \eqref{eq:hr} the matched value stays bounded away from $0$. Thus, no fixed half-angle can satisfy \eqref{eq:matching} for large $N$, and $\alpha_N\to\pi/2$. Define $\varphi_N>0$ by
\begin{align}
    \cos\alpha_N = \frac{\varphi_N}{\sqrt N},
    \label{eq:phiN}
\end{align}
so that \eqref{eq:alpha-asymp} is equivalent to $\varphi_N\to\sqrt{2\lambda}$.

For fixed $\varphi>0$ set $\mathcal{G}_N(\varphi) := \Phi_\text{cap}\big(\cos^{-1}(\varphi/\sqrt N),N\big)$. We claim
\begin{align}
    \lim_{N\to\infty}\mathcal{G}_N(\varphi) = \mathcal{G}(\varphi) := \tfrac12\erfc\!\left(\frac{\varphi}{\sqrt2}\right) .
    \label{eq:cap-limit}
\end{align}
Let $u$ be uniform on $S^{N-1}$ with first coordinate $u_1$, whose density is
\begin{align*}
    f_N(x) = \frac{\Gamma(N/2)}{\sqrt\pi\,\Gamma\!\left(\frac{N-1}{2}\right)}(1-x^2)^{\frac{N-3}{2}}, \qquad x\in(-1,1) .
\end{align*}
The Maxwell--Poincar\'e--Borel lemma states that $\sqrt N u_1\xrightarrow{d}\mathcal{N}(0,1)$. Equivalently, under $x = t/\sqrt N$, we have the following pointwise convergence for fixed $t$,
\begin{align*}
    \frac{1}{\sqrt N} f_N(t/\sqrt N) \to \frac{1}{\sqrt{2\pi}}e^{-t^2/2}.
\end{align*}
Since $\Phi_\text{cap}$ is rotation invariant, we may take the axis to be $e_1$, so that $C_\text{circ}\cap S^{N-1} = \{u : u_1>\cos\alpha\}$ and $\Phi_\text{cap}(\alpha,N) = \Prob[u_1>\cos\alpha]$. Therefore,
\begin{align}
    \mathcal{G}_N(\varphi) = \int_{\varphi/\sqrt N}^1 f_N(x)\,\d x = \int_\varphi^{\sqrt N}\frac{1}{\sqrt N} f_N(t/\sqrt N)\,\d t .
    \label{eq:rescaled}
\end{align}

To interchange the limit with the integral, we bound the integrand uniformly in $N$. Writing $c_N = \Gamma(N/2)/\Gamma\!\left(\frac{N-1}{2}\right)$, the standard ratio asymptotics $\Gamma(x+s)/\Gamma(x) \sim x^s$ gives $c_N/\sqrt N\to1/\sqrt2$, so $c_N/\sqrt{\pi N}$ is bounded in $N$. Using $1-a\le e^{-a}$, for $t^2\le N$ and $N\ge6$,
\begin{align}
    \begin{split}
    \left(1-\frac{t^2}{N}\right)^{\frac{N-3}{2}} &\le \exp\!\left(-\frac{(N-3)t^2}{2N}\right) \\
    &= e^{-t^2/2}e^{3t^2/(2N)} \le e^{-t^2/4},
    \end{split}
    \label{eq:domination-bound}
\end{align}
since $3t^2/(2N)\le t^2/4$ once $N\ge6$. As $f_N$ is supported on $(-1,1)$, the tail beyond $\sqrt N$ contributes nothing, so \eqref{eq:domination-bound} dominates the integrand of \eqref{eq:rescaled} by an $N$-independent integrable function on $[\varphi,\infty)$, and dominated convergence applies. 
Therefore, we obtain the desired result in \eqref{eq:cap-limit},
\begin{align*}
    \lim_{N\to\infty}\mathcal{G}_N(\varphi) = \int_\varphi^\infty\frac{1}{\sqrt{2\pi}}e^{-t^2/2}\,\d t = \tfrac12\erfc\Big(\frac{\varphi}{\sqrt2}\Big).
\end{align*}

It remains to feed the matching condition into this limit. By \eqref{eq:matching}, \eqref{eq:phiN} and \eqref{eq:hr},
\begin{align}
    \mathcal{G}_N(\varphi_N) = \Phi(C) \longrightarrow \tfrac12\erfc(\sqrt\lambda) = \mathcal{G}(\sqrt{2\lambda}).
    \label{eq:match}
\end{align}
Each $\mathcal{G}_N$ is strictly decreasing in $\varphi$, and $\mathcal{G}$ is a continuous strictly decreasing bijection from $(0,\infty)$ onto $(0,\frac12)$. Fix $\varepsilon\in(0,\sqrt{2\lambda})$ and set $\varphi^\pm = \sqrt{2\lambda}\pm\varepsilon$, so that $\mathcal{G}(\varphi^+)<\mathcal{G}(\sqrt{2\lambda})<\mathcal{G}(\varphi^-)$ strictly. Applying \eqref{eq:cap-limit} at $\varphi^\pm$ and using \eqref{eq:match} yields that
\begin{align*}
    \mathcal{G}_N(\varphi^+) < \mathcal{G}_N(\varphi_N) < \mathcal{G}_N(\varphi^-),\,\text{for sufficiently large $N$},
\end{align*}
and monotonicity of $\mathcal{G}_N$ yields $\varphi^-<\varphi_N<\varphi^+$. Since $\varepsilon>0$ was arbitrary and $\varphi_N\to\sqrt{2\lambda}$, using \eqref{eq:phiN} yields \eqref{eq:alpha-asymp}.

\section{Moments of the exit time from a circular cone}
\label{app:cone-moments}

Let $C_\text{circ}\subset\R^N$ be the circular cone of angle $\alpha$ about the axis $\omega$, and $\tau_\text{circ}$ the exit time of the Brownian motion $U$ 
from $C_{\rm{circ}}$. Exit time moments are governed by the iterated Dirichlet problems
\begin{align}
    \begin{split}
    D\,\Delta v_k(x) &= -k\,v_{k-1}(x), \quad x \in C_\text{circ}, \quad \text{and} \\
    v_k(x) &= 0, \quad x \in \partial C_\text{circ} .
    \end{split}
    \label{eq:moment-hierarchy}
\end{align}
with $v_0 \equiv 1$. Because $C_{\rm{circ}}$ is unbounded, \eqref{eq:moment-hierarchy} does not determine $v_k$ uniquely, and a solution need not equal the moment $\mathbb{E}[\tau_\text{circ}^k]$.
We therefore proceed in two steps. First, we construct an explicit solution $v_k$ of \eqref{eq:moment-hierarchy}, from now on reserving the symbol $v_k$ for this solution. Next, we show that it bounds the moment from above, $\mathbb{E}[\tau_\text{circ}^k] \leq v_k(x)$ (Lemma \ref{lem:upper}), which is all that the proof of Theorem~\ref{thm:main} requires.

\paragraph{Separation of variables.}

Write the radius $r = \|x\|$ and dot product $z = \langle x/\|x\|,\omega\rangle = \cos\theta$, and look for solutions of the form
\begin{align}
    v_k(x) = r^{2k}w_k(z) .
    \label{eq:ansatz}
\end{align}
From the polar form of the Laplacian in \eqref{eq:polar-laplacian}, we have that
\begin{align*}
    \Delta\big(r^{2k}w(z)\big) = r^{2k-2}\Big[\Delta_\text{sph}w + 2k(2k+N-2)w\Big],
\end{align*}
and for a function only of $z$,
\begin{align*}
    \Delta_\text{sph}w = (1-z^2)w'' - (N-1)z\,w' .
\end{align*}
If we substitute \eqref{eq:ansatz} into \eqref{eq:moment-hierarchy}, then the powers of $r$ cancel and the hierarchy becomes the following sequence of ordinary differential equations in $z\in(\cos\alpha,1]$,
\begin{align}
\begin{split}
\mathcal{L}_k[w_k]
&:=(1-z^2)w_k'' - (N-1)z\,w_k' + \mu_k w_k = -\frac{k}{D}w_{k-1},
\\ \mu_k
&:= 2k(2k+N-2),
\end{split}
\label{eq:wk-ode}
\end{align}
with boundary condition $w_k(\cos\alpha) = 0$. 
Each $w_k$ is a polynomial of degree $2k$. To see this, apply $\mathcal{L}_k$ to a monomial,
\begin{align}
\begin{split}
\mathcal{L}_k[z^{2j}]
&=2j(2j-1)\,z^{2j-2} \\
&\quad+ \big[\mu_k - 2j(2j+N-2)\big]z^{2j}, \quad j \geq 1,
\end{split}
\label{eq:Lk-monomial}
\end{align}
with $\mathcal{L}_k[1] = \mu_k$.
In particular, if $j =k$, then $\mathcal{L}_k[z^{2k}] = 2k(2k-1)z^{2k-2}$ by the definition of $\mu_k$. Thus, $\mathcal{L}_k$ maps the span of $\{1,z^2,\cdots, z^{2k}\}$ into the span of $\{1,z^2,\cdots,z^{2k-2}\}$, which contains $w_{k-1}$ by induction starting from $w_0 = 1$.
Matching coefficients in \eqref{eq:wk-ode} determines $b_j$ in $w_k = \sum_{j=0}^k b_j z^{2j}$ recursively with the boundary condition $w_k(\cos\alpha) = 0$.


\paragraph{The mean exit time.}

For $k=1$, $\mu_1 = 2N$, and \eqref{eq:Lk-monomial} gives $\mathcal{L}_1[z^2] = 2$ and $\mathcal{L}_1[1] = 2N$. Thus, for $w_1 = b_1 z^2 + b_0$,
\begin{align*}
    \mathcal{L}_1[w_1] = 2b_1 + 2Nb_0 = -\frac{1}{D},
\end{align*}
which determines $b_0$ in terms of $b_1$. Imposing the boundary condition $w_1(\cos \alpha) = 0$ then determines $b_1$. Thus, we have that
\begin{align*}
    b_1 = \frac{1}{2D(N \cos^2\alpha - 1)}, \quad b_0 = -\frac{b_1}{N} - \frac{1}{2ND},
\end{align*}
Evaluating the ansatz \eqref{eq:ansatz} at $x=u_0$, where $z=1$ and $r = \|u_0\|$, gives
\begin{align}\label{eq:v1}
    v_1(u_0) = \|u_0\|^2 w_1(1) = \Big(\frac{\|u_0\|^2}{2D}\Big)\Big(\frac{1-\cos^2\alpha}{N\cos^2\alpha-1}\Big).
\end{align}
For $N \cos^2\alpha > 1$, the expression \eqref{eq:v1} is the closed form of the mean exit time $\mathbb{E}[\tau_\text{circ}]$ obtained by Ben-Naim and Krapivsky \cite{bnk2010,bnk2013}.

In particular, the matched cone satisfies $\cos\alpha_N = \varphi_N/\sqrt N$ with $\varphi_N\to\sqrt{2\lambda}$ by \eqref{eq:alpha-asymp}. Thus, we have $N\cos^2\alpha_N - 1 = \varphi_N^2-1$, and therefore as $N\to\infty$,
\begin{align*}
    w_1(1) &= \frac{1}{2D(\varphi_N^2-1)}\Big(1-\frac1N\Big) - \frac{1}{2ND} \to \frac{1}{2D(2\lambda-1)} .
\end{align*}
With \eqref{eq:u0-limit} this gives 
\begin{align}
    \lim_{N \to \infty}v_1(u_0) = \frac{L^2}{2D(2\lambda - 1)}.
\end{align}

\paragraph{Higher moments and the Hermite limit.}
For a general moment $k$, we rescale the angular variable to the width of the cap by setting
\begin{align*}
    z = \frac{s}{\sqrt N}, \qquad \tilde w_k(s) := N^k w_k\left(\frac{s}{\sqrt N}\right),
\end{align*}
so that the boundary sits at the fixed location $s = \varphi_N$ while the pole recedes to $s = \sqrt N$. Under this substitution, the differential operator is
\begin{align}
    \mathcal{L}_k = N\Big(\mathcal{A}_1 + \frac{\mu_k}{N}\Big) + \mathcal{A}_0,
    \label{eq:ou-limit}
\end{align}
where
\begin{align*}
    \mathcal{A}_1= \partial_s^2 - s\,\partial_s, \quad \mathcal{A}_0 = -s^2 \partial_s^2 + s\partial_s
\end{align*}
Since $\mu_k/ N \to 2k$ as $N\to\infty$, the leading operator converges to the generator of the Ornstein--Uhlenbeck process, whose polynomial eigenfunctions are exactly the probabilists' Hermite polynomials, $(\partial_s^2 - s\partial_s)\mathcal{H}_{2k} = \mathcal{A}_1\mathcal{H}_{2k}= -2k\mathcal{H}_{2k}$, as follows from \eqref{eq:hermite-gf}.
Since $w_k(z) = N^{-k}\tilde w_k(s)$ and $w_{k-1}(z) = N^{-(k-1)}\tilde w_{k-1}(s)$, dividing \eqref{eq:wk-ode} by $N^{1-k}$ gives the exact equation
\begin{align}
    \left(\mathcal{A}_1 + \frac{\mu_k}{N} + \frac{1}{N}\mathcal{A}_0\right)\tilde w_k = -\frac{k}{D}\tilde w_{k-1}, \qquad \tilde w_k(\varphi_N) = 0 .
    \label{eq:wk-exact}
\end{align}
Letting $N\to\infty$ formally, with $\varphi_N\to\varphi := \sqrt{2\lambda}$, gives the limiting problem
\begin{align}
    (\mathcal{A}_1 + 2k)\, \bar w_k = - \frac{k}{D}\, \bar w_{k-1}, \qquad \bar w_k(\varphi) = 0, \qquad \bar w_0 = 1 .
    \label{eq:wk-leading}
\end{align}
We first solve \eqref{eq:wk-leading} and then show that $\tilde w_k$ converges to $\bar w_k$. Since the Hermite polynomials are linearly independent, the limiting solution can be decomposed by
\begin{align*}
    \bar w_k(s) = \sum_{j=0}^k \psi_{k,j} \mathcal{H}_{2j}(s).
\end{align*}
Substituting into \eqref{eq:wk-leading} and matching coefficients gives
\begin{align}
    \psi_{k,j} = - \frac{k}{2(k-j)D} \psi_{k-1,j}, \quad j = 0,1,\cdots,k-1. \label{eq:psi-recursion}
\end{align}
Iterating from $j$ to $k$ gives
\begin{align}
    \psi_{k,j} = \left[\prod_{j' = j+1}^k \frac{-j'}{2(j' - j)D}\right] \psi_{j,j} 
    = \left(\frac{-1}{2D}\right)^{k-j} \binom{k}{j} \psi_{j,j}.
    \label{eq:psi-iterated}
\end{align}
Every coefficient is thus fixed by the diagonal coefficients, which are supplied by the boundary condition.

We claim
\begin{align}
    \psi_{k,k} = \frac{1}{(2D)^{k}\,\mathcal{H}_{2k}(\varphi)} ,
    \label{eq:psi-diagonal}
\end{align}
and argue by induction. Each step divides by $\mathcal{H}_{2j}(\varphi)$, $j\le k$, which is positive because $\lambda>\lambda^{(k)}$ gives $\varphi>h_{2k}\ge h_{2j}$. For $k=0$, $\bar w_0 = 1 = \mathcal{H}_0$ gives
$\psi_{0,0}=1$, which is \eqref{eq:psi-diagonal}. Assume
\eqref{eq:psi-diagonal} holds below level $k$. Then by \eqref{eq:psi-iterated},
for $j\le k-1$,
\begin{align*}
    \psi_{k,j}\mathcal{H}_{2j}(\varphi)
    &= \frac{(-1)^{k-j}}{(2D)^{k-j}}\binom{k}{j}
      \frac{\mathcal{H}_{2j}(\varphi)}{(2D)^{j}\mathcal{H}_{2j}(\varphi)} \\
    &= \frac{(-1)^{k-j}}{(2D)^{k}}\binom{k}{j},
\end{align*}
so that the boundary condition $\bar w_k(\varphi)=0$ gives
\begin{align*}
    \psi_{k,k}\mathcal{H}_{2k}(\varphi)
    &= -\sum_{j=0}^{k-1}\psi_{k,j}\mathcal{H}_{2j}(\varphi) \\
    &= -\frac{1}{(2D)^{k}}\left[-1 + \sum_{j=0}^{k}(-1)^{k-j}\binom{k}{j}\right] \\
    &= \frac{1}{(2D)^{k}},
\end{align*}
which is again \eqref{eq:psi-diagonal}.

It remains to show that $\tilde w_k\to\bar w_k$ and to evaluate at $z = 1$. Let $\mathcal{P}_k$ be the space of even polynomials in $s$ of degree at most $2k$, with monomial basis $\{1,s^2,\dots,s^{2k}\}$. Both $\mathcal{A}_1$ and $\mathcal{A}_0$ map $\mathcal{P}_k$ into itself, with
\begin{align*}
    \mathcal{A}_1 s^{2j} &= 2j(2j-1)s^{2j-2} - 2j\,s^{2j}, \\
    \mathcal{A}_0 s^{2j} &= -2j(2j-2)\,s^{2j},
\end{align*}
so the operator $\mathcal{M}_N := \mathcal{A}_1 + \mu_k/N + \mathcal{A}_0/N$ in \eqref{eq:wk-exact} is represented on $\mathcal{P}_k$ by an upper bidiagonal matrix. Its off-diagonal entries $2j(2j-1)$ do not depend on $N$, and its diagonal entries are
\begin{align*}
    d_j^{(N)} &= \frac{\mu_k - 2j(2j+N-2)}{N} \\
    &= \frac{2(k-j)(N-2+2k+2j)}{N} \ \longrightarrow\ 2(k-j) .
\end{align*}
Thus $d_k^{(N)} = 0$ for every $N$, while $d_j^{(N)}\ne0$ for $j<k$. For a right side $f\in\mathcal{P}_{k-1}$, back substitution from the top coefficient down therefore shows that every solution of $\mathcal{M}_N p = f$ in $\mathcal{P}_k$ has the form $p = p_N[f] + \beta\,q_N$ with $\beta\in\R$ free. Here $q_N$ solves $\mathcal{M}_N q_N = 0$ with leading coefficient $1$, and $p_N[f]$ is the solution whose $s^{2k}$ coefficient vanishes. Their coefficients are obtained from those of $f$ by finitely many additions, multiplications, and divisions by $d_j^{(N)}$, $j<k$. They therefore converge to the coefficients of the corresponding solutions $p_\infty[f]$ and $q_\infty$ for the operator $\mathcal{A}_1 + 2k$, and $q_\infty = \mathcal{H}_{2k}$, its monic polynomial eigenfunction. The boundary condition fixes $\beta_N = -p_N[f](\varphi_N)/q_N(\varphi_N)$.

We now argue by induction on $k$, starting from $\tilde w_0 = \bar w_0 = 1$. Suppose the coefficients of $\tilde w_{k-1}$ converge to those of $\bar w_{k-1}$. Then the coefficients of $p_N[f_N]$, with $f_N := -(k/D)\tilde w_{k-1}$, converge as well. Polynomials of fixed degree whose coefficients converge also converge uniformly on compact sets. Since $\varphi_N\to\varphi$, this gives $p_N[f_N](\varphi_N)\to p_\infty[\bar f](\varphi)$, with $\bar f := -(k/D)\bar w_{k-1}$, and $q_N(\varphi_N)\to\mathcal{H}_{2k}(\varphi)$, which is positive because $\varphi>h_{2k}$. Hence $\beta_N$ converges, and the coefficients of $\tilde w_k$ converge to those of the unique solution $\bar w_k$ of \eqref{eq:wk-leading}.

Finally, write $\tilde w_k(s) = \sum_{j=0}^k c_j^{(N)}s^{2j}$. By the definition of $\tilde w_k$,
\begin{align*}
    w_k(1) = N^{-k}\tilde w_k(\sqrt N) = \sum_{j=0}^{k} c_j^{(N)}\,N^{j-k} .
\end{align*}
Every term with $j<k$ vanishes as $N\to\infty$ because its coefficient converges, and $c_k^{(N)}$ converges to the leading coefficient of $\bar w_k$. Since the Hermite polynomials are monic, this coefficient is $\psi_{k,k}$, and therefore
\begin{align}
    \lim_{N \to \infty} w_k(1) = \psi_{k,k} = \frac{1}{(2D)^k\,\mathcal{H}_{2k}(\sqrt{2\lambda})} .
\end{align}
Combined with \eqref{eq:ansatz} and \eqref{eq:u0-limit}, the solution at the starting point satisfies
\begin{align}
    \lim_{N\to\infty}v_k(u_0) &= \lim_{N \to \infty} \|u_0\|^{2k}w_k(1) \nonumber \\
    &= \left(\frac{L^2}{2D}\right)^k\frac{1}{\mathcal{H}_{2k}(\sqrt{2\lambda})},
    \label{eq:cone-moment-limit}
\end{align}
which is the right side of \eqref{eq:half-moments} with $n = 2k$.

By construction, $v_k$ solves \eqref{eq:moment-hierarchy}, but, as noted at the start of this section, this does not identify $v_k$ with a moment. 
The cone is unbounded and therefore we are not guaranteed that there is a unique solution. However, for our purposes, we need only an upper bound, since the matching lower bound is already given by \eqref{eq:fatou}.  The following result supplies the required upper bound.

\begin{lemma}\label{lem:upper}
Suppose $v_j(x)\ge0$ for all $x \in C_\text{\rm circ}$ and every $j \leq k$. Then
$\E_x[\tau_{\rm{circ}}^j]\le v_j(x)$ for every $x\in C_{\rm circ}$ and every $j \leq k$.
\end{lemma}

\begin{proof}
Let $\tau:=\tau_\text{circ}$ and, for $m \geq 1$, let $\tau^{(m)} := \tau\wedge m\wedge\inf\{t:\|U(t)\|>m\}$.
We argue by induction on $j$.
For $j = 0$, the claim is $\mathbb{E}_x[\tau^0] = 1 = v_0$. Let $1 \leq j \leq k$ and assume $\mathbb{E}_y[\tau^{j-1}] \leq v_{j-1}(y)$ for all $y \in C_{\rm circ}$. 
Write $U(t) = x + \sqrt{2D} W(t)$ with $W$ a standard Brownian motion in $\mathbb{R}^N$.
Applying It\^o's formula to $v_j(U(\tau^{(m)}))$ and using $D\Delta v_j = - j v_{j-1}$ gives
\begin{align*}
    v_j(U(\tau^{(m)}))
    &= v_j(x) + \sqrt{2D} \int_0^{\tau^{(m)}}\nabla v_j(U(s))\cdot dW(s)\\
    &\quad- j\int_0^{\tau^{(m)}} v_{j-1}(U(s))\,\d s.
\end{align*}
The stochastic integral has mean zero, because $\nabla v_j$ is bounded on $\{\|x\| \leq m\}$ and $\tau^{(m)} \leq m$. Taking expectations, and using $v_j \geq 0$ to drop 
the left side,
\begin{align*}
    j\,\E_x\bigg[\int_0^{\tau^{(m)}} v_{j-1}(U(s))\,\d s\bigg] &= v_j(x) - \mathbb{E}_x[v_j(U(\tau^{(m)}))] \\
    &\le v_j(x).
\end{align*}
Since $v_{j-1} \geq 0$ and $\tau^{(m)} \to \tau$, monotone convergence as $m\to\infty$ gives the same bound with $\tau$ in place of $\tau^{(m)}$. 
Finally, writing $\tau^j = j \int_0^\tau (\tau-s)^{j-1} ds$ and applying the Markov property at time $s$ gives
\begin{align*}
    \E_x[\tau^j] &= j\,\E_x\!\left[\int_0^\tau (\tau-s)^{j-1}\d s\right] \\
    &= j\int_0^\infty\,\E_x\!\left[ 1_{s<\tau}(\tau-s)^{j-1}\right] ds \\
    &= j\,\E_x\!\left[\int_0^\tau \E_{U(s)}[\tau^{j-1}]\,\d s\right]\\
    &\le j\,\E_x\!\left[\int_0^\tau v_{j-1}(U(s))\,\d s\right]
    \le v_j(x),
\end{align*}
where the first inequality is the induction hypothesis.
\end{proof}

Note that Lemma~\ref{lem:upper} yields finiteness and the bound simultaneously. Combining this result with \eqref{eq:fatou} and \eqref{eq:mean-domination}, an upper bound converging to the right side of \eqref{eq:cone-moment-limit}
closes the argument (Section~\ref{app:proof}). Everything therefore reduces to positivity of $v_j$, and thus of $w_j$ on the cap, for every $j \leq k$.

\paragraph{Positivity.}
Let $\Lambda_N$ denote the principal Dirichlet eigenvalue of $-\Delta_\text{sph}$ on the spherical cap of angle $\alpha_N$, $\Omega_N = C_\text{circ}\cap S^{N-1}$. The corresponding eigenfunction is positive and depends only on $z$ (owing to rotational symmetry).

\begin{lemma}\label{lem:positivity}
If $\Lambda_N>\mu_k$, then $w_j(z)\ge0$ for all $z \in [\cos\alpha_N,1]$ and for every $j\le k$.
\end{lemma}

\begin{proof}
Since $\mu_j\le\mu_k<\Lambda_N$ for $j\le k$, the operator
$-\mathcal{L}_j = -\Delta_\text{sph}-\mu_j$ has principal Dirichlet eigenvalue
$\Lambda_N-\mu_j>0$ on $\Omega_N$. The maximum principle therefore applies to
$-\mathcal{L}_j$, which is consequently invertible with a nonnegative Green
function. We now use induction on $j$. The base case is $w_0=1\ge0$. If $w_{j-1}\ge0$, then
$-\mathcal{L}_j[w_j] = (j/D)\,w_{j-1}\ge0$ by \eqref{eq:wk-ode}, and thus
$w_j\ge0$.
\end{proof}

\begin{lemma}\label{lem:threshold}
Let $\lambda>\lambda^{(k)}$. Then $\Lambda_N>\mu_k$ for all sufficiently large $N$.
\end{lemma}

\begin{proof}
Let $P$ be the monic polynomial of degree $2k$ that solves $\mathcal{L}_k[P] = 0$. In the rescaled variable, it is the polynomial $q_N$ constructed above, $q_N(s) = N^k P(s/\sqrt{N})$. 
Let $\zeta_N<1$ be the largest zero of $P$. By construction, $P$ is a Dirichlet eigenfunction of $-\Delta_\text{\rm sph}$
with eigenvalue $\mu_k$ on the cap $\Omega' := \{z>\zeta_N\}$, and it does not
vanish inside $\Omega'$ but does on the boundary $\partial \Omega'$. Thus, it is the principal eigenfunction and $\Lambda(\Omega')=\mu_k$.

The principal Dirichlet eigenvalue is monotone under inclusion. In other words, if $\Omega\subset\Omega'$ then $H_0^1(\Omega)\subset H_0^1(\Omega')$, so the infimum of the Rayleigh quotient over the smaller space is at least as large, giving $\Lambda(\Omega)\ge\Lambda(\Omega')$, with strict inequality when the inclusion is strict. Hence, $\Lambda_N > \mu_k$ if and only if $\Omega_N\subsetneq\Omega'$, which is equivalent to $\cos\alpha_N > \zeta_N$.

It remains to compare $\cos\alpha_N$ and $\zeta_N$, both of which vanish at rate $1/\sqrt N$.
The polynomial $q_N(s)$ is monic of degree $2k$, and its coefficients converge to those of $\mathcal{H}_{2k}$, as shown above. 
For monic polynomials of fixed degree, coefficient-wise convergence implies convergence of the zeros, so $\sqrt N\,\zeta_N\to h_{2k}$. On the other hand, $\sqrt N\cos\alpha_N=\varphi_N\to\sqrt{2\lambda}$ by \eqref{eq:alpha-asymp}.
Since $\lambda>\lambda^{(k)}$ means $\sqrt{2\lambda}>h_{2k}$ by \eqref{eq:lambda-k}, the inequality $\cos\alpha_N>\zeta_N$ holds for all sufficiently large $N$.
\end{proof}

Combining Lemmas~\ref{lem:threshold}, \ref{lem:positivity} and \ref{lem:upper} yields that for $\lambda>\lambda^{(k)}$ and $N$ large,
\begin{align}
    \E\big[\tau_\text{circ}^k\big] \ \le \ v_k(u_0) = \|u_0\|^{2k}w_k(1) ,
    \label{eq:cone-upper}
\end{align}
and the right side of \eqref{eq:cone-upper} is finite and converges to the limit in \eqref{eq:cone-moment-limit}.

\section{Proof of Theorem~\ref{thm:main}}
\label{app:proof}

Fix an integer $k\ge1$ and fix $\lambda>\lambda^{(k)}$. 


\paragraph{Upper bound.}
By \eqref{eq:tauC-TN}, $T_N = \tau_C$ surely, where $C = \Sigma^{-1/2}\R^N_+$. Let $C_\text{circ}$ be the circular cone with axis through $u_0$ and $\Phi(C_\text{circ}) = \Phi(C)$. 
Its half-angle satisfies $\cos\alpha_N\sim\sqrt{2\lambda/N}$ by \eqref{eq:alpha-asymp}.
Using \eqref{eq:mean-domination} and \eqref{eq:cone-upper}, we have that for all sufficiently large $N$,
\begin{align*}
    \E[T_N^k] = \E[\tau_C^k] \le \E\big[\tau_{C_\text{circ}}^k\big] \leq \|u_0\|^{2k} w_k(1),
\end{align*}
and by \eqref{eq:cone-moment-limit}, we have that
\begin{align}
    \limsup_{N\to\infty}\E[T_N^k] \ \le\ 
    \left(\frac{L^2}{2D}\right)^k\frac{1}{\mathcal{H}_{2k}(\sqrt{2\lambda})} < \infty.
    \label{eq:final-upper}
\end{align}

\paragraph{Lower bound and finiteness.}
By Fatou's lemma \eqref{eq:fatou} and \eqref{eq:final-upper},
\begin{align*}
    \E[\tau_\lambda^k] \leq \liminf_{N \to \infty} \E[T_N^k] \leq \limsup_{N \to \infty} \E[T_N^k] < \infty.
\end{align*}
In particular, $\E[\tau_\lambda^k]$ is finite. The identity \eqref{eq:half-moments}, which was derived under this finiteness, therefore applies with $n = 2k$ and gives
\begin{align}
    \liminf_{N \to \infty}\E [T_N^k] \geq \E[\tau_\lambda^k] = \left(\frac{L^2}{2D}\right)^k \frac{1}{\mathcal{H}_{2k}(\sqrt{2\lambda})}.
    \label{eq:final-lower}
\end{align}
Combining \eqref{eq:final-lower} and \eqref{eq:final-upper}, the limit infimum and limit supremum are equal, which proves \eqref{eq:main} for $\lambda > \lambda^{(k)}$. Additionally, the same chain of inequalities with $\E[\tau_{C_{\rm circ}}^k]$ in the middle shows that
\begin{align}
    \lim_{N \to \infty} \E[\tau_{C_{\rm circ}}^k] = \E[\tau_\lambda^k].
\end{align}

\paragraph{Below the threshold.}
For $\lambda\le\lambda^{(k)}$, $\E[\tau_\lambda^k] = \infty$ by the sign criterion of Section~\ref{app:fastest}, so $\E[T_N^k]\to\infty$ by \eqref{eq:fatou}. \hfill$\square$

\section{Monotonicity in the correlation and general sequences}
\label{app:monotone}

Write $T_N^{(\rho)}$ for the fastest first-passage time \eqref{eq:model} at correlation $\rho\in[0,1]$, with $N$, $L$, $D$ fixed.

\begin{proposition}\label{prop:slepian}
For every $N\ge1$ and $t\ge0$, the survival probability $\Prob(T_N^{(\rho)}>t)$ is nondecreasing in $\rho\in[0,1]$. Consequently $\E[(T_N^{(\rho)})^k] = k\int_0^\infty t^{k-1}\Prob(T_N^{(\rho)}>t)\,\d t$ is nondecreasing in $\rho$ for every $k>0$.
\end{proposition}

\begin{proof}
Let $I := \{1,\dots,N\}\times[0,t]$ and $G^{(\rho)}_{n,s} := X_n(s)-L = Z(s)+V_n(s)$ for $(n,s)\in I$. The process $G^{(\rho)}$ is mean-zero Gaussian with continuous paths and covariance
\begin{align*}
    \E\big[G^{(\rho)}_{n,s}G^{(\rho)}_{m,u}\big] &= 2D\min(s,u) \\
    &\quad\times\big[\rho+(1-\rho)\delta_{nm}\big].
\end{align*}
The variance $2Ds$ does not depend on $\rho$, and for $\rho\le\rho'$, the covariance satisfies $\E[G^{(\rho)}_{n,s}G^{(\rho)}_{m,u}]\le\E[G^{(\rho')}_{n,s}G^{(\rho')}_{m,u}]$.

Slepian's inequality~\cite{slepian1962} states that stronger correlation keeps the searchers closer to each other, which makes an early arrival less likely. More precisely, let $G$ and $G'$ be mean-zero Gaussian processes on $I$ with continuous paths, equal variances, and $\E[G_iG_j]\le\E[G'_iG'_j]$ for all $i,j\in I$. Then
\begin{align*}
    \Prob\Big(\inf_{I}G>b\Big)\le\Prob\Big(\inf_{I}G'>b\Big), \qquad b\in\R .
\end{align*}
The inequality in Ref.~\cite{slepian1962} is stated for Gaussian vectors and extends to $I$ by approximation on finite grids. By continuity of the paths, $T_N^{(\rho)}>t$ if and only if $X_n(s)>0$ for all $(n,s)\in I$, which means that $\inf_I G^{(\rho)}>-L$. Taking $G=G^{(\rho)}$, $G'=G^{(\rho')}$, and $b=-L$ gives
\begin{align*}
    \Prob\big(T_N^{(\rho)}>t\big)\le\Prob\big(T_N^{(\rho')}>t\big), \quad \rho\le\rho' .
\end{align*}
For every $k>0$, the nonnegative random variable $T_N^{(\rho)}$ satisfies
\begin{align*}
    \E\big[(T_N^{(\rho)})^k\big] = k\int_0^\infty t^{k-1}\,\Prob\big(T_N^{(\rho)}>t\big)\,\d t ,
\end{align*}
which may be infinite. Since the integrand is nondecreasing in $\rho$ for every $t$, the moment must be nondecreasing in $\rho$.
\end{proof}

Proposition~\ref{prop:slepian} extends Theorem~\ref{thm:main} from the exact scaling \eqref{eq:scaling} to any sequence $\rho_N$ for which
$\lambda_N=(1-\rho_N)\ln N$ has a limit $\lambda\in[0,\infty]$. When this limit is strictly positive and finite,  $0<\lambda<\infty$, we place $\rho_N$ between two exact scalings. When this limit is 
$\lambda=0$ or $\lambda=\infty$, a single exact scaling bounds $\rho_N$ from
one side. For $0<\lambda\le\ln N$, let $\rho(\lambda,N) := 1-\lambda/\ln N\in[0,1)$, so that Theorem~\ref{thm:main} concerns $T_N^{(\rho(\lambda,N))}$. Denote by
\begin{align*}
    f_k(\lambda) :=
    \begin{cases}
        \left(\dfrac{L^2}{2D}\right)^{k}\dfrac{1}{\mathcal{H}_{2k}(\sqrt{2\lambda})}, & \lambda>\lambda^{(k)},\\[2mm]
        \infty, & \lambda\le\lambda^{(k)},
    \end{cases}
\end{align*}
the limit in Theorem~\ref{thm:main}, and let
\begin{align*}
    \tau_0 := \inf\{t\ge0 : L+\sqrt{2D}\,W_0(t)\le0\}
\end{align*}
be the first-passage time of a single searcher, which is $\tau_\lambda$ at $\lambda=0$.

\begin{corollary}\label{cor:general}
Let $\rho_N\in[0,1]$ and $\lambda_N := (1-\rho_N)\ln N$.
\begin{enumerate}
    \item[(a)] If $\lambda_N\to\lambda\in(0,\infty)$, then $T_N\to\tau_\lambda$ in probability and $\E[T_N^k]\to f_k(\lambda)$ for every $k\ge1$.
    \item[(b)] If $\lambda_N\to0$, then $T_N\to\tau_0$ in probability and $\E[T_N^k]\to\infty$ for every $k\ge1$.
    \item[(c)] If $\lambda_N\to\infty$, then $\E[T_N^k]\to0$ for every $k\ge1$.
\end{enumerate}
Here $T_N$, $\tau_\lambda$, and $\tau_0$ are built from the same $W_0$, as in Section~\ref{app:fastest}.
In particular, $\E[T_N]\to0$ if and only if $(1-\rho_N)\ln N\to\infty$.
\end{corollary}

\begin{proof}
We first note that $\lambda\mapsto\Prob(\tau_\lambda>t)$ is nonincreasing and continuous on $[0,\infty)$. Indeed, $\sup_{s\le t}|R_\lambda(s)-R_{\lambda'}(s)| = 2\sqrt{Dt}\,|\sqrt\lambda-\sqrt{\lambda'}|$, and $R_\lambda$ crosses $0$ strictly at $\tau_\lambda$ almost surely, so $\tau_{\lambda'}\to\tau_\lambda$ almost surely as $\lambda'\to\lambda$ by the continuity of the hitting map used in Section~\ref{app:fastest}. Each $\tau_\lambda$ has a continuous distribution.

(a) The convergence in probability is \eqref{eq:hit-conv}, which holds for such sequences by the paragraph \emph{General sequences} in Section~\ref{app:fastest}. 
For the moments, fix $0<\underline{\lambda}<\lambda<\overline{\lambda}$. For all large $N$, $\underline{\lambda}\le\lambda_N\le\overline{\lambda}\le\ln N$, so $\rho(\overline{\lambda},N)\le\rho_N\le\rho(\underline{\lambda},N)$, and Proposition~\ref{prop:slepian} gives
\begin{align*}
    \Prob\big(T_N^{(\rho(\overline{\lambda},N))}>t\big)\le\Prob(T_N>t)\le\Prob\big(T_N^{(\rho(\underline{\lambda},N))}>t\big).
\end{align*}
By \eqref{eq:hit-conv}, the outer terms converge to $\Prob(\tau_{\overline{\lambda}}>t)$ and $\Prob(\tau_{\underline{\lambda}}>t)$. Letting $\underline{\lambda},\overline{\lambda}\to\lambda$ gives $\Prob(T_N>t)\to\Prob(\tau_\lambda>t)$. For the moments, the same sandwich and Theorem~\ref{thm:main} give $f_k(\overline{\lambda})\le\liminf_N\E[T_N^k]\le\limsup_N\E[T_N^k]\le f_k(\underline{\lambda})$. If $\lambda>\lambda^{(k)}$, choose $\underline{\lambda}>\lambda^{(k)}$ and use the continuity of $f_k$ on $(\lambda^{(k)},\infty)$. If $\lambda\le\lambda^{(k)}$, then $f_k(\overline{\lambda})\to\infty$ as $\overline{\lambda}\downarrow\lambda$, because $\mathcal{H}_{2k}(\sqrt{2\overline{\lambda}})\downarrow0$ when $\lambda=\lambda^{(k)}$ and $f_k(\overline{\lambda})=\infty$ for $\overline{\lambda}\le\lambda^{(k)}$ otherwise.

(b) Since $\lambda_N\to0$ forces $\rho_N\to1$, the bound in the paragraph \emph{General sequences} of Section~\ref{app:fastest} applies with $\lambda=0$, where its last term vanishes, so $\sup_{t\le T}|R_N(t)-R_0(t)|\xrightarrow{P}0$ with $R_0(t):=L+\sqrt{2D}\,W_0(t)$. Since $R_0$ crosses $0$ strictly at $\tau_0$ almost surely, the continuity of the hitting map gives $T_N\to\tau_0$ in probability. For the moments, for every $\overline{\lambda}>0$, eventually $\lambda_N\le\overline{\lambda}\le\ln N$, so $\rho_N\ge\rho(\overline{\lambda},N)$, and Proposition~\ref{prop:slepian} with Theorem~\ref{thm:main} gives $\liminf_N\E[T_N^k]\ge f_k(\overline{\lambda})$.
Choosing $\overline{\lambda}\le\lambda^{(1)}\le\lambda^{(k)}$ also gives
\begin{align*}
    \liminf_{N\to\infty}\E[T_N^k]\ge f_k(\overline{\lambda})=\infty .
\end{align*}

(c) For every $\underline{\lambda}>\lambda^{(k)}$, eventually $\lambda_N\ge\underline{\lambda}$, so $\rho_N\le\rho(\underline{\lambda},N)$, and Proposition~\ref{prop:slepian} and Theorem~\ref{thm:main} give
\begin{align*}
    \limsup_{N\to\infty}\E[T_N^k]\le f_k(\underline{\lambda}).
\end{align*}
The right side tends to $0$ as $\underline{\lambda}\to\infty$, since $\mathcal{H}_{2k}(x)\to\infty$ as $x\to\infty$.

For the last claim, if $\lambda_N\not\to\infty$, a subsequence has $\lambda_N\to\lambda<\infty$, along which $\E[T_N]$ tends to $f_1(\lambda)>0$ or to $\infty$ by (a) and (b), applied along the subsequence.
\end{proof}

Corollary~\ref{cor:general} shows that the scale $1-\rho\sim1/\ln N$ is the boundary between success and failure of redundancy. In particular, any mechanism with $1-\rho_N = \mathcal{O}(N^{-\alpha})$, $\alpha>0$, falls under (b).

\section{Monte Carlo moments}
\label{app:mc}

\begin{figure*}
    \centering
    \includegraphics[width=\textwidth]{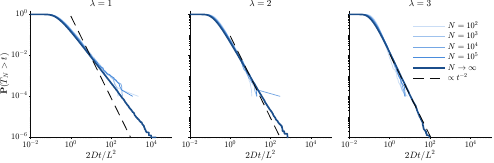}
    \caption[Survival function for various $\lambda$]{Survival function $\Prob(T_N>t)$ for $\lambda=1,2,3$ (left to right). Thin curves show Monte Carlo estimates for $N=10^2$ to $10^5$, darker for larger $N$. The thick curve shows the limit $N\to\infty$, and the dashed line is proportional to $t^{-2}$. The second moment of $T_N$ is finite only if the tail decays faster than $t^{-2}$, which holds only for $\lambda>\lambda^{(2)}=(3+\sqrt6)/2$.}
    \label{fig:S1}
\end{figure*}

\begin{figure*}
    \centering
    \includegraphics[width=\textwidth]{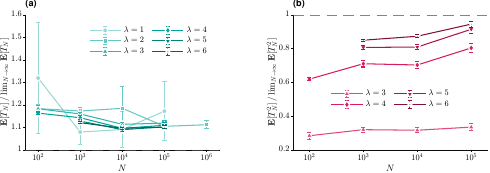}
    \caption{Convergence of the moments of $T_N$. Ratio of the Monte Carlo moments to their limits as $N\to\infty$, Eq.~\eqref{eq:main}, for (a) the mean, $\lambda=1,\dots,6$, and (b) the second moment, $\lambda=3,\dots,6$, whose limit is finite. Each point uses $10^4$ samples. Error bars show the standard error from $10$ independent batches of $10^3$ samples. For $\lambda=1$ and $2$, the tail of $T_N$ is too heavy for this error estimate to be reliable.}
    \label{fig:S2}
\end{figure*}

We simulate the searchers in units $L=1$ and $2D=1$. On a time grid with steps $\Delta t=\max(10^{-5},\,4\times10^{-3}t)$, which grow with $t$ to reach long times at a fixed relative resolution $\Delta t/t$, each searcher is updated by $X_n\leftarrow X_n+\sqrt{\rho\,\Delta t}\,\xi_0+\sqrt{(1-\rho)\Delta t}\,\xi_n$, where $\xi_0$ is shared by all searchers and $\xi_0,\xi_1,\dots,\xi_N$ are independent standard normal variables. Grid values are therefore statistically exact samples. A searcher at positive positions $x$ and $y$ at the two ends of a step crosses $0$ within the step with probability $e^{-2xy/\Delta t}$ (Brownian-bridge correction), and we treat these crossings as independent across searchers, which is accurate because crossings within a step are rare. The first-passage time is then drawn uniformly within the step. Each realization uses its own random-number substream, and we draw $10^4$ realizations for each $(\lambda,N)$. These samples give the markers of Fig.~2(a) of the main text and the finite-$N$ curves of Figs.~\ref{fig:S1} and~\ref{fig:S2}. The limit survival function in Fig.~\ref{fig:S1} is obtained from $4\times10^6$ paths of the limit process \eqref{eq:Rlambda}, simulated up to $t=10^6$ with steps that grow in proportion to $t$ and the same bridge correction.

Figure~\ref{fig:S2} compares the Monte Carlo moments of $T_N$ with their limits \eqref{eq:main}, and Fig.~\ref{fig:S1} compares the survival function $\Prob(T_N>t)$ with that of the limit. Each point uses $10^4$ independent samples.

\bibliography{library}